%% file: main.tex
\pdfoutput=1
\documentclass[10pt,twocolumn,letterpaper]{article}
\usepackage[top=.89in,bottom=.85in,left=.74in,right=.74in,columnsep=.26in,nohead]{geometry}
\usepackage[T1]{fontenc}
\usepackage{lmodern,microtype,amsmath,amssymb,booktabs,tabularx,graphicx,tikz,caption,enumitem,needspace}
\usepackage{etoolbox,pbalance}
\usepackage[raggedright]{titlesec}
\titlespacing*{\section}{0pt}{2.1ex plus .6ex minus .2ex}{1.0ex}
\titlespacing*{\subsection}{0pt}{1.9ex plus .5ex minus .2ex}{.9ex}
\usetikzlibrary{arrows.meta,positioning,calc,fit,backgrounds,patterns,shapes.geometric,decorations.pathreplacing}
\input{figures/style}
\usepackage[colorlinks=true,allcolors=black!80,bookmarksnumbered=true,pdfusetitle]{hyperref}
\title{ZeroCDC: One-to-Many Database Replication Without a Change Log}
\author{Andreas Andreakis}
\setlist{nosep,leftmargin=1.6em}
\let\savedus\_
\renewcommand{\_}{\savedus\allowbreak}
\newcolumntype{Y}{>{\raggedright\arraybackslash}X}
\newcolumntype{L}[1]{>{\raggedright\arraybackslash}p{#1}}
\newcommand{\id}[1]{\texttt{#1}}
\newcommand{\state}[1]{\textsf{#1}}

\begin{document}
\pagestyle{plain}
\makeatletter
\twocolumn[%
{\centering
\vspace*{15pt}
{\fontsize{14.1}{19}\bfseries\selectfont\@title\par}
\vspace{16pt}
{\large\@author\par}
\vspace{24pt}}]
\makeatother
\begin{abstract}
Keeping derived copies in sinks such as a search index or data
warehouse synchronized with a primary database is a common problem in
data infrastructure. With log access, change data capture (CDC) tails
the transaction log to propagate live changes. Because logs have
limited retention, tailing captures only recent changes, so populating
a new sink or repairing a drifted one also requires copying existing
rows.

Some primaries withhold log access and allow only read-only
queries. Other sources expose no change log at all. Querying the source
observes current state rather than intermediate changes, which
suffices when sinks serve the latest values. Still, two problems
arise. If live writes and separate backfill or repair jobs update a
sink independently, they can race and overwrite newer data. If an
overdue retry or direct edit modifies a sink while the source stays
unchanged, inspecting only the source sees no change and leaves that
sink stale.

ZeroCDC replicates current state from one source to many sinks using
read-only primary-key queries. One local hub reads the source in
chunks and shares scans across sinks to populate new and update
existing ones. The hub can also receive optional key-only hints from
applications and read those rows back from the source. To prevent write races, the hub is the sole writer per sink,
routing backfills, updates and repairs in one durable queue. To catch
drift that source queries miss, a read-only audit compares primary
rows, the hub's per-sink fingerprints and live sink rows. In-place
repair then rewrites only rows that disagree and can also remove
orphan rows.

We implement ZeroCDC in Rust, formally verify safety and convergence
in Lean~4 and TLA+ and evaluate primary read load and drift repair in
local containers.
\end{abstract}
\input{reconciliation/overview}
\input{reconciliation/scan}
\input{reconciliation/delivery}
\input{reconciliation/repair}
\input{reconciliation/adapters}
\input{reconciliation/migration}
\input{reconciliation/evaluation}
\input{reconciliation/discussion}
\Needspace{11\baselineskip}
\section*{AI assistance disclosure}
The author used Gemini~4 Carbon, Gemini~4 Neon and ChatGPT Astra~6.3
to help design and review the protocol, implement it in Rust and
conduct the experiments.
These tools also assisted with the Lean proofs, the TLA+
models and the drafting and revision of the manuscript.
Claude Opus~5.5 helped design several figures.
The author takes full responsibility for the paper's content
and conclusions.
\Needspace{10\baselineskip}
\begingroup\small\linespread{0.93}\selectfont\raggedright
\clubpenalty=150\widowpenalty=150
\patchcmd{\thebibliography}{\usecounter{enumiv}}{\usecounter{enumiv}\setlength{\itemsep}{0pt}\setlength{\parsep}{0pt}}{}{}
\bibliographystyle{unsrt}
\bibliography{main}
\endgroup
\end{document}

%% file: figures/style.tex
\ifdefined\zcfigurestyle\else
\def\zcfigurestyle{}
\tikzset{
  zc/canvas/.style={x=1cm, y=1cm,
    every node/.style={font=\sffamily\fontsize{9}{10.8}\selectfont, text=black!88},
    >={Stealth[length=4.2pt,width=3.2pt]}},
  zc/note/.style={font=\sffamily\fontsize{8}{9.6}\selectfont, text=black!62},
  zc/head/.style={font=\sffamily\bfseries\fontsize{9}{10.8}\selectfont},
  zc/caps/.style={font=\sffamily\bfseries\fontsize{9}{10.8}\selectfont},
  zc/lit/.style={font=\ttfamily\fontsize{9}{10.8}\selectfont},
  zc/txt/.style={anchor=west, inner sep=0pt},
  zc/mask/.style={fill=white, inner sep=1.5pt},
  zc/panel/.style={draw=black!26, line width=.6pt, fill=black!4, rounded corners=2pt},
  zc/box/.style={draw=black!88, line width=.65pt, fill=white, rounded corners=1.5pt,
    align=center, inner xsep=4pt, inner ysep=3pt},
  zc/soft/.style={zc/box, draw=black!55, fill=black!4},
  zc/hero/.style={zc/box, draw=black!75, fill=black!75, text=white},
  zc/ghost/.style={zc/box, draw=black!50, densely dashed, text=black!75},
  zc/cell/.style={draw=black!88, line width=.5pt, fill=black!11, minimum height=.38cm,
    inner xsep=3pt, inner ysep=0pt, zc/lit},
  zc/key/.style={draw=black!55, line width=.5pt, fill=white, minimum width=.75cm,
    minimum height=.56cm, inner sep=0pt},
  zc/flow/.style={->, draw=black!88, line width=.8pt},
  zc/arrow/.style={->, draw=black!88, line width=.6pt},
  zc/check/.style={->, draw=black!88, line width=.6pt, densely dashed},
  zc/hint/.style={->, draw=black!50, line width=.6pt, densely dashed},
  zc/guide/.style={draw=black!28, line width=.45pt},
  zc/divider/.style={draw=black!35, line width=.45pt},
  zc/rule/.style={draw=black!63, line width=.55pt},
  zc/open/.style={circle, draw=black!88, fill=white, line width=.6pt, minimum size=5pt, inner sep=0pt},
  zc/solid/.style={circle, draw=black!88, fill=black!83, line width=.6pt, minimum size=5pt, inner sep=0pt},
  zc/page/.style={rounded corners=1pt, draw=black!65, line width=.45pt},
  zc/page full/.style={zc/page, fill=black!74},
  zc/page idle/.style={zc/page, fill=black!13},
  zc/page kept/.style={zc/page, fill=white, densely dashed},
  zc/page spilled/.style={zc/page, pattern=north east lines, pattern color=black!60}}
\fi

%% file: reconciliation/overview.tex
\section{Introduction}\label{sec:intro}

It is common for applications to store canonical data in a primary
database while maintaining derived copies in downstream datastores
that each serve a distinct query workload. An order service, for example, may commit
orders to PostgreSQL, index them in OpenSearch for customer lookup,
replicate them to ClickHouse for analytics and maintain a copy in a
second PostgreSQL database. Each downstream sink needs to stay
aligned with the primary as orders are placed, updated or deleted.

Having the application update the primary database and then write to
each sink from the same request handler introduces a dual
write~\cite{dualwrite2026}. If the process crashes between
committing to PostgreSQL and updating OpenSearch or if concurrent
writes and network retries reach the two stores in different orders,
the index remains silently stale. Adding more sinks compounds the
problem by giving every writing service more network calls to
coordinate and more partial failures to recover from.

Log-based change data capture (CDC) avoids application dual writes by
letting the application commit once to the primary database while a
connector tails the transaction log and propagates committed changes
downstream. Because databases retain transaction logs for a bounded
time or size, tailing the log captures only recent mutations rather
than the full table history. Populating a newly added sink or
repairing an existing one after downstream data loss or corruption
therefore also requires copying existing rows from the source.
Traditional snapshots can stall writes or hold back live
events during a long table read, whereas DBLog-based incremental
snapshots~\cite{dblog2020,debezium37,flinkcdc37} interleave
primary-key chunks with the live log so replication keeps flowing.

That architecture assumes that the pipeline is allowed to consume a
transaction log and that the source exposes one. In practice, another team or vendor may manage the database,
granting only a read-only SQL role while withholding replication-log
access (such as replication slots in PostgreSQL or the binary log in
MySQL). Database owners may
also decline to host replication slots because an unconsumed slot can
retain enough write-ahead log segments to exhaust primary
storage~\cite{postgres17}. Other sources, such as key-value stores
like Redis or internal services behind an HTTP API, expose no change
stream at all. We focus on sources that support ordered primary-key
queries with no source-log access.

Without source-log access, one approach is to let applications write
directly to a sink and run a background job to patch missed writes or
backfill a new target. Because the application and the background job
write to the sink independently with no shared synchronization point,
the repair job can itself corrupt fresh state. If the job reads an
order as \state{shipped} just before a live request updates the order
to \state{delivered} in both the primary and the index, the slower
job can arrive second, overwrite the index back to \state{shipped}
and exit cleanly, leaving customers looking at stale delivery status.
The same race arises whenever an initial backfill runs alongside live
application writes to a new sink, so bootstrap, ongoing replication
and repair must coordinate through a single writer per sink.

We present ZeroCDC, a one-to-many state replication protocol that
provides this synchronization point using read-only primary-key
queries and no changes to the source schema. Applications commit only
to the primary database while a single local \emph{hub} scans the
source in small, rate-limited chunks, persists per-sink fingerprints and
pending writes atomically in local SQLite storage and delivers
updates to each sink through its own durable queue. Attaching a new
sink starts an online chunked copy of existing rows without pausing
updates to established sinks. Applications that control the write
path can optionally send the hub a key-only hint after committing so
the hub reads the authoritative row back from the primary before the
next scan pass.

Recording what the hub has read from the source still does not
prove what a sink currently returns to readers. If an overdue retry
from a legacy service or a manual edit alters a sink directly while
the primary row stays unchanged, subsequent source scans see the same
primary fingerprint as before and skip the row without repairing the
sink. ZeroCDC closes this gap with a read-only three-way \emph{audit}
comparing primary rows, the hub's remembered per-sink fingerprints
and live sink rows. An on-demand \emph{Refresh} then repairs missing
or mismatched rows in place and can also remove orphan rows. All
repairs flow through the same per-sink queue as live updates.

The price of operating without source-log access or primary triggers
is recurring read load on the source. To characterize that trade-off
in a controlled setting, we benchmark a two-core PostgreSQL primary
holding a 100,000-row table feeding three sinks in local containers.
At a steady 1,000 transactions per second with spare primary
headroom, PostgreSQL sustains the full offered write rate with or
without ZeroCDC, while the extra reads raise CPU use and commit
latency. When
eight unthrottled writers drive the two-core primary at peak
throughput, background scanning reduces peak write throughput by
23.5\% and emitting a key hint on
every commit increases that reduction to 35.8\% even with batched
read-backs. In a companion drift test with two PostgreSQL sinks, a three-way
audit found all 120 injected discrepancies in the corrupted target.
\emph{Refresh} fixed them in 120 logical writes and left the healthy
sink untouched because compare-before-write skips rows that already
agree.

Our single-process Rust reference implementation supports SQL,
ordered key-value and HTTP sources with a single ordered primary key.
We formally verify the protocol's core safety and convergence
properties in Lean~4 and TLA+. The source code, formal specifications
and benchmark logs are available at
\url{https://github.com/aandreakis/zerocdc}. We
focus on replicating current row state, leaving composite primary
keys, automated schema evolution, distributed hub failover and
cross-table transactional snapshots outside the scope of this paper.
Section~\ref{sec:choose} examines the guarantees obtainable from
read-only queries. Sections~\ref{sec:overview} to~\ref{sec:repair}
present the architecture and protocol, while
Sections~\ref{sec:adapters} and~\ref{sec:migration} cover storage
adapters and deployment migration. We evaluate the system in
Section~\ref{sec:eval}, describe the formal verification in
Section~\ref{sec:verified} and discuss related work in
Section~\ref{sec:discuss}.

\section{State replication without source-log access}
\label{sec:choose}

Querying a table directly observes current row state rather than
intermediate transition history. If an order moves from
\state{pending} to \state{paid} and back to \state{pending} between
two reads, both queries return the same row as an order that never
changed. Observing net state suffices for derived views such as a
search index or cache that serve the latest record, whereas workflows
that must act on every transition, such as issuing a payment receipt,
require a durable record of each event. A transactional outbox records events in the application's
committing transaction~\cite{dualwrite2026} to feed a common change
log~\cite{olep2019} and database triggers capture row changes inside
the engine. Both require permission to add schema
objects on the primary, so neither is available on read-only SQL
roles, key-value stores such as Redis or external HTTP APIs.

When a pipeline can only read current rows, scanning an entire table
on every pass adds steady read work, making it tempting to poll only
for rows that appear new or modified since the last query. Both
common cursor shortcuts can silently miss committed changes on a live
database. A high-watermark poller that remembers the largest primary
key seen so far and queries \id{WHERE pk > last\_seen} never revisits
updates or deletes on earlier keys and can even skip inserts: if one
transaction allocates key~41 and a concurrent transaction allocates
key~42 and commits first, advancing the cursor to~42 permanently
bypasses key~41 when it commits afterward.

Polling \id{WHERE updated\_at > cursor} revisits modified rows when
every writing path maintains an indexed timestamp column, making
range reads inexpensive when few rows change. Because a hard delete
removes the row outright, however, no timestamp remains for the query
to return. Even for inserts and updates, databases that assign timestamps
before commit let an earlier-stamped transaction commit after the
poller passes a newer one. Adding a fixed lookback window still
misses transactions whose commit delay exceeds
it~\cite{jensen2001,loglesstheory2026}.

\begin{table*}[t]
\centering\footnotesize
\setlength{\tabcolsep}{5.5pt}
\renewcommand{\arraystretch}{1.10}
\caption{Non-CDC synchronization approaches when source-log
access is unavailable. Relational primaries continue writing
their internal crash-recovery log in every approach.}
\label{tab:nolog}
\begin{tabularx}{\linewidth}{@{}L{3.40cm}L{2.45cm}L{2.25cm}L{2.10cm}L{2.85cm}Y@{}}
\toprule
Approach & Source setup & Live changes & Empty sink & Drift repair & Primary load\\
\midrule
Outbox or triggers & Table or trigger & Recorded events & Needs backfill & Drift unseen & Scales with writes\\
Application dual writes~\cite{dualwrite2026} & All writing apps & Drops on crash & Needs backfill & Races live writes & No extra reads\\
Timestamp polling~\cite{jensen2001} & Indexed timestamp & Misses deletes & If rows stamped & Drift unseen & Index range scan\\
Snapshot diff~\cite{labio1996} & Read-only access & Current state & Full dump & Check or rebuild sink & Full dump bursts\\
\textbf{ZeroCDC} & Read-only access & Current state & Online chunks & In-place repair & Bounded scan + reads\\
\bottomrule
\end{tabularx}
\end{table*}

Table~\ref{tab:nolog} compares non-CDC approaches across the full
synchronization lifecycle: populating an empty sink with existing
rows, keeping up with ongoing writes and repairing drift when a sink
loses rows, holds wrong values or retains orphan rows. Outboxes,
triggers and application dual writes only forward mutations that
occur after they are enabled, so attaching a new sink months later
still requires a separate backfill that must avoid racing live writes
as described in Section~\ref{sec:intro}. Periodic snapshot differencing~\cite{labio1996} works with read-only
source access, populates an empty sink on its first run and detects
inserts, updates and deletes across successive dumps. Full table
dumps create bursty primary load, while comparing two source copies
leaves out-of-band sink corruption invisible unless the target is
rebuilt.

For a small table refreshed once a day with no competing downstream
writes, reloading the target from a fresh snapshot can be simpler
than running a continuous service. When sinks must track an actively written table and recover in place
without a parallel rebuild or stale reload window, ZeroCDC shares
one primary-key scan across them. It also inspects live destination
rows during audits and repairs so intact rows with no pending writes are not rewritten.

\subsection{What applications see}

A sink can acknowledge a write before application queries observe its
effect: OpenSearch buffers document updates until the next index
refresh makes them searchable and ClickHouse can retain multiple
versions of a key before background merges settle while an
application view selects the latest row. ZeroCDC therefore defines
agreement in terms of the reader query an application uses to inspect
each sink. Each \emph{route} binds a source table, the subset of
columns copied to a sink, the reader query used to check that sink
and a deletion policy. Under the default \emph{preserve} policy, the
hub inserts missing rows and updates mapped columns without ever
deleting sink rows, which keeps replication safe when a target table
also holds records written outside ZeroCDC. Under \emph{mirror}, the
hub treats the target as owned by the source and removes rows
confirmed absent at the primary behind the dedicated-target deletion
safeguards in Section~\ref{sec:delete}.

For any key whose copied source columns stop changing, such as an
order that settles at \state{delivered} while other orders continue
updating, our goal is that fresh reader queries against each sink
eventually return those values and continue doing so, while a mirror
eventually reflects confirmed absence as well. Per-key convergence requires complete, authoritative source reads so
live rows are not mistaken for deletions. It also needs intact local
hub storage, sufficient scan and delivery capacity and finite key
churn within each pass so scans terminate despite concurrent
inserts, plus key enumeration and deletion budget on mirrors.

When an external writer or an overdue network retry leaves a sink
stale, a repair write must reach that sink after the last interfering
write. Because an out-of-band edit to an otherwise unchanged row does
not alter the primary, it can persist until an operator runs an
explicit \emph{Refresh} or enables periodic repairs. Finally, agreement holds per key rather than as an atomic cross-key
snapshot. Because the hub walks primary keys in bounded page reads
instead of holding one long transaction, two pages can reflect
different instants. Readers may briefly observe part of a multi-row
transaction while independent sinks catch up.

\section{System architecture}\label{sec:overview}

\begin{figure*}[t]
\centering\input{figures/alternatives/topology}\par
\caption{One local hub shares primary-key reads of the source
across all three sinks and queues updates independently for each
sink. Applications can optionally send key-only hints so the hub
reads changed rows back from the source between scan pages.}
\label{fig:topology}
\end{figure*}
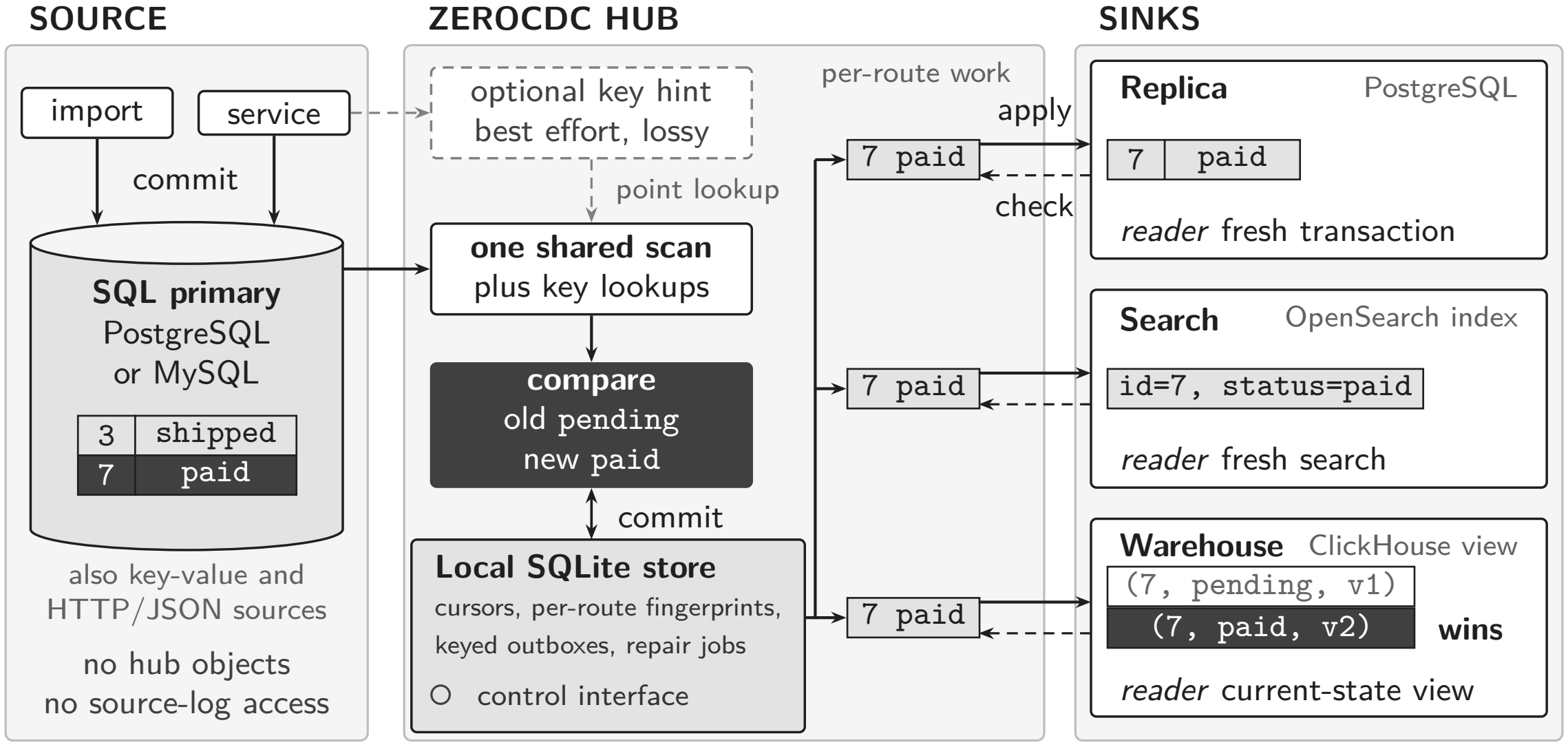

Figure~\ref{fig:topology} illustrates how ZeroCDC connects the order
service from Section~\ref{sec:intro} to its downstream stores.
Applications commit changes only to PostgreSQL, while a single local
hub reads the exemplary \id{orders} table and fans updates out to the
relational replica, OpenSearch and ClickHouse. Instead of running a
separate poller per sink and reading the same table three times, the
hub reads each source page once, selects the columns configured for
each route and compares a fingerprint of those columns against the
fingerprint it remembers for that sink.

Making fan-out reliable across heterogeneous sinks requires durable
local coordination before any network write leaves the hub. When an
order changes from \state{pending} to \state{paid}, all three sinks
need the new status, yet the hub could crash or hit a sink timeout
after updating OpenSearch and before updating the other two stores.
Before dispatching any sink request, the hub therefore commits the
updated per-sink fingerprints, the queued sink writes and its scan
progress together in one local SQLite transaction. Each sink drains
its own queue independently so OpenSearch can clear its acknowledged
item while pending writes for slower sinks remain safely queued. For each source table, the hub serializes local recording of scans,
hints and repairs so overlapping reads of the same key cannot
overwrite remembered fingerprints out of order. Sink delivery
workers run concurrently.

ZeroCDC installs no helper tables, triggers or timestamp columns on
the source. At startup and on reconnect, the hub validates the
primary key and mapped column types against the source catalog so
adding an unmapped column does not disturb existing routes, whereas
changing the type of a replicated column halts all routes on that source table for
re-qualification. Qualification also verifies that no mirror target
overlaps any other configured source or sink, because a mirror
deletes keys absent from its source and sharing a physical table
could erase another route's rows or create a replication cycle.

\subsection{Bootstrap, continuous replication and repair}

When a new sink joins the hub, \emph{Bootstrap} schedules an online
initial copy from the start of the table in primary-key order while
applications continue writing to the primary and established delivery
workers keep draining updates. Recording the next full scan pass
prevents any partial shared pass from marking the initial copy
complete early. Once
bootstrapped, a route enters \emph{Follow}, where repeated source
scans skip rows whose per-sink fingerprints have not changed and
optional key-only hints from applications trigger targeted primary-key
lookups between scan pages.

After external interference, operators can run a read-only
\emph{audit} to check sink agreement without changing data. To fix
discrepancies in place, \emph{Refresh} compares live sink rows
against the source over a single key, a key list, a key range or the
whole table. Because
Bootstrap, Follow, hints and Refresh all enqueue writes through the
same durable per-sink queue in the hub, backfills and repairs cannot
race ongoing updates and neither applications nor external repair
scripts write directly to managed sinks.

\subsection{Reading sources and writing sinks}

The hub requires only three read operations from a source adapter:
finding the current upper key, reading the next bounded page in
primary-key order and looking up a batch of specific keys. On SQL
sources, each query runs in its own short committed
snapshot~\cite{berenson1995} rather than holding a transaction open
across a full table scan, avoiding long-lived snapshots that retain
old row versions and impede vacuuming on an active
primary~\cite{postgres17}. The source
interface must return every live row within each queried range
because silent filtering, such as row-level security or a partial API
view, produces the same result as a deleted row and cannot be
distinguished from the outside. By contrast, failed queries,
incomplete responses and undecodable values provide no evidence of
deletion and never authorize removals, which also pass through the
deletion guards in Section~\ref{sec:delete}.

On the destination side, every sink adapter supports batched inserts
and updates together with primary-key readback of mapped columns so
the hub can resolve ambiguous retries and compare live sink values
during audits and repairs. Sinks configured under the \emph{mirror}
policy additionally support batched deletes and ordered enumeration
of existing sink keys so covering sweeps can discover orphan rows
that no longer exist at the primary.

%% file: figures/alternatives/topology.tex
{\setlength{\abovedisplayskip}{0pt}\setlength{\belowdisplayskip}{0pt}
\begin{equation*}
\begin{tikzpicture}[zc/canvas]
\path[use as bounding box] (0,0) rectangle (15,7.2);
\path[zc/panel] (0.02,0.02) rectangle (3.5,6.7);
\path[zc/panel] (3.85,0.02) rectangle (10.0,6.7);
\path[zc/panel] (10.3,0.02) rectangle (14.98,6.7);
\node[zc/caps, anchor=west] at (0.12,6.96) {SOURCE};
\node[zc/caps, anchor=west] at (3.95,6.96) {ZEROCDC HUB};
\node[zc/caps, anchor=west] at (10.4,6.96) {SINKS};
% Source: writers commit to the primary. The cylinder is drawn first so the arrow tips stay visible.
\node[zc/box, minimum width=1.45cm] (w1) at (0.9,6.05) {import};
\node[zc/box, minimum width=1.45cm] (w2) at (2.6,6.05) {service};
\path[draw=black!88, line width=0.65pt, fill=black!11] (0.26,4.8) -- (0.26,2.05) arc[start angle=180, end angle=360, x radius=1.5, y radius=0.2] -- (3.26,4.8) -- cycle;
\path[draw=black!88, line width=0.65pt, fill=black!4] (1.76,4.8) ellipse [x radius=1.5, y radius=0.2];
\draw[zc/flow] (w1.south) -- (0.9,4.97);
\draw[zc/flow] (w2.south) -- (2.6,4.97);
\node at (1.75,5.42) {commit};
\node[zc/head] at (1.76,4.3) {SQL primary};
\node[align=center] at (1.76,3.72) {PostgreSQL\\or MySQL};
\node[zc/cell, minimum width=0.55cm] at (0.99,2.95) {3};
\node[zc/cell, minimum width=1.55cm] at (2.04,2.95) {shipped};
\node[zc/cell, minimum width=0.55cm, fill=black!75, text=white] at (0.99,2.57) {7};
\node[zc/cell, minimum width=1.55cm, fill=black!75, text=white] at (2.04,2.57) {paid};
\node[zc/note, align=center] at (1.76,1.42) {also key-value and\\HTTP/JSON sources};
\node[align=center, text=black!75] at (1.76,0.55) {no hub objects\\no source-log access};
% hub: one shared read stage, one comparison, one local store.
\node[zc/ghost, text width=2.8cm] (hint) at (5.65,6.05) {optional key hint\\best effort, lossy};
\node[zc/box, text width=2.8cm] (scan) at (5.65,4.55) {\textbf{one shared scan}\\plus key lookups};
\node[zc/hero, text width=2.8cm] (cmp) at (5.65,3.05) {\textbf{compare}\\old \texttt{pending}\\new \texttt{paid}};
\draw[zc/hint] (w2.east) -- (hint.west);
\draw[zc/hint] (hint.south) -- node[zc/note, right=3pt] {point lookup} (scan.north);
\draw[zc/flow] (3.26,4.55) -- (scan.west);
\draw[zc/flow] (scan.south) -- (cmp.north);
\path[draw=black!88, line width=0.65pt, fill=black!11, rounded corners=1.5pt] (3.92,0.1) rectangle (7.7,1.95);
\node[anchor=west] at (4.02,1.68) {\textbf{Local SQLite store}};
\node[zc/note, font=\sffamily\fontsize{7.1}{8.8}\selectfont, text=black!80, anchor=west] at (4.02,1.28) {cursors, per-route fingerprints,};
\node[zc/note, font=\sffamily\fontsize{7.1}{8.8}\selectfont, text=black!80, anchor=west] at (4.02,0.92) {keyed outboxes, repair jobs};
\node[circle, draw=black!75, line width=0.6pt, minimum size=5pt, inner sep=0pt] at (4.2,0.46) {};
\node[zc/note, text=black!80, anchor=west] at (4.43,0.46) {control interface};
\draw[<->, draw=black!88, line width=0.7pt] (cmp.south) -- (5.65,1.95);
\node[anchor=west] at (5.78,2.17) {commit};
% Per-route work leaves the store separately for each sink.
\draw[draw=black!88, line width=0.8pt] (7.7,1.2) -- (7.8,1.2) -- (7.8,5.6);
\node[zc/note] at (8.77,6.42) {per-route work};
\foreach \yy in {5.6,3.4,1.2} {
  \draw[zc/flow] (7.8,\yy) -- (8.1,\yy);
  \node[zc/cell, minimum width=1.27cm, anchor=west] at (8.1,\yy) {7 paid};
  \draw[zc/flow] (9.37,\yy+0.15) -- (10.45,\yy+0.15);
  \draw[zc/check] (10.45,\yy-0.15) -- (9.37,\yy-0.15);
}
\node[anchor=south] at (9.91,5.8) {apply};
\node[anchor=north] at (9.91,5.4) {check};
% Sinks and the reader each one is checked through.
\path[draw=black!88, line width=0.65pt, fill=white, rounded corners=1.5pt] (10.45,4.65) rectangle (14.83,6.55);
\node[zc/head, anchor=west] at (10.6,6.27) {Replica};
\node[zc/note, anchor=east] at (14.68,6.27) {PostgreSQL};
\node[zc/cell, minimum width=0.55cm, anchor=west] at (10.6,5.6) {7};
\node[zc/cell, minimum width=1.3cm, anchor=west] at (11.15,5.6) {paid};
\node[anchor=west] at (10.6,4.93) {\textit{reader} fresh transaction};
\path[draw=black!88, line width=0.65pt, fill=white, rounded corners=1.5pt] (10.45,2.45) rectangle (14.83,4.35);
\node[zc/head, anchor=west] at (10.6,4.07) {Search};
\node[zc/note, anchor=east] at (14.68,4.07) {OpenSearch index};
\node[zc/cell, anchor=west] at (10.6,3.4) {id=7, status=paid};
\node[anchor=west] at (10.6,2.73) {\textit{reader} fresh search};
\path[draw=black!88, line width=0.65pt, fill=white, rounded corners=1.5pt] (10.45,0.25) rectangle (14.83,2.15);
\node[zc/head, anchor=west] at (10.6,1.9) {Warehouse};
\node[zc/note, anchor=east] at (14.68,1.9) {ClickHouse view};
\node[zc/cell, anchor=west, minimum width=2.95cm, fill=white, text=black!60] at (10.6,1.5) {(7, pending, v1)};
\node[zc/cell, anchor=west, minimum width=2.95cm, fill=black!75, text=white] at (10.6,1.1) {(7, paid, v2)};
\node[zc/head, anchor=west] at (13.66,1.1) {wins};
\node[anchor=west] at (10.6,0.52) {\textit{reader} current-state view};
\end{tikzpicture}
\end{equation*}}

%% file: reconciliation/scan.tex
\section{Shared primary-key scanning}\label{sec:scan}

Without source-log access, the hub detects both updates and deletions
by comparing each ordered primary-key page from the source against
the keys it already remembers in that range. If earlier passes over
\id{orders} recorded keys~1 to~10 and the next query over that range
returns keys~1, 2, 3, 5, 6, 8, 9 and~10, the eight returned rows
supply the latest column values for the sinks while the comparison
against remembered keys flags~4 and~7 as missing. Before treating
either missing key as deleted, the hub issues direct primary-key
lookups for~4 and~7 at the primary so a concurrent modification or
reinsertion while the page was read does not produce a false
deletion.

Remembering previously observed keys also matters beyond the current
tail of the table. If deletions lower the primary's largest live key
from~920 to~900, a pass that stopped at the current maximum of~900
would never inspect what happened to key~920. At the start of each
pass, the hub therefore pins an inclusive upper bound equal to the
larger of the primary's current maximum key and the highest key still
remembered for any participating sink. Fixing this bound up front
covers tail deletions and guarantees that the pass does not chase
newly appended keys above the bound indefinitely, leaving those newer
keys for the following pass.

\subsection{Reading a page under concurrent writes}

On a large table, loading every remembered key into memory at once
would be impractical, so the hub streams both sequences in
primary-key order by reading up to \(L\) rows from the source and up
to \(L\) distinct remembered keys from SQLite in each step. For a
step size of \(L=2\) where the primary returns keys~3 and~9, if
SQLite holds only remembered key~7 in the remaining range, neither
page has hidden entries below~9, allowing the hub to process keys~3,
7 and~9, verify missing key~7 directly at the primary and advance
strictly above~9. When SQLite instead returns a full page with keys~4 and~7, key~8
could sit on the next local page. Advancing straight to~9 would
skip~8, so the hub stops the step at~7 and resumes both streams
strictly above~7.

In general, any stream that fills its page of \(L\) entries may have
additional keys immediately after its last returned element. When
neither page is full, the hub has reached the end of both streams.
Otherwise it sets the step's inclusive endpoint to the minimum of the
last keys across all full pages, ensuring that no unprocessed key in
either stream lies at or below the chosen endpoint. When both pages
are full and contain disjoint keys, the larger of the two final keys
falls outside that endpoint, so one step processes at most \(2L-1\)
distinct keys. In SQLite, the local stream merges remembered keys across all
participating routes on that table, counting shared keys once.
Deduplicating before applying the limit \(L\) ensures duplicate
per-sink entries never make an unexhausted stream look shorter than
\(L\).
Continuing strictly above the last processed key also avoids
computing a domain successor at maximum integer bounds or over text
keys. Ordered stream comparison likewise underlies snapshot
differencing~\cite{labio1996} and shared scans in online index
construction~\cite{mohan1992}, extended here to merge a live,
concurrently updated source table with independent per-sink key sets.

Because each source page executes as an independent short read,
consecutive pages can reflect different instants. A row inserted
behind the cursor waits until the next pass, whereas a key missing
from a range page always receives a fresh point lookup in case it was
reinserted after the page query ran. Pinning the upper bound stops appends above it from prolonging a
pass. Unbounded ordered domains such as variable-length strings also
need finite key churn within the remaining range. Otherwise,
repeated inserts like \state{"a"}, \state{"aa"} and \state{"aaa"}
below \state{"b"} at page size one could starve progress toward
\state{"b"}. Finite key domains with strict cursor advancement
exclude such starvation automatically.

Read errors and unrepresentable values are isolated rather than
treated as absences. An incomplete or failed source query leaves the
scan cursor unchanged for retry, while individual rows containing
values that a sink cannot represent are isolated and reported per
key so healthy rows continue flowing. If a whole-table read ever
returns empty, the hub immediately engages the empty-source deletion
guard described in Section~\ref{sec:delete} before any removal can be
queued, preventing an empty view or misconfigured filter from draining
a mirror.

\subsection{Remembering what each sink needs}\label{sec:admit}

Updating remembered fingerprints separately from queued sink writes
would break crash recovery: if the hub recorded a new fingerprint for
an order that changed to \state{paid} and crashed before persisting
OpenSearch's pending update, a restart re-reading \state{paid} from
the primary would see a matching fingerprint and skip OpenSearch
while the index still held \state{pending}. To prevent that gap, the
hub commits updated per-sink fingerprints, pending sink writes and
scan cursor progress together in a single SQLite transaction,
keeping all remote source queries and sink writes outside that
transaction so network latency never holds the local database lock.

For each sink, the hub stores a SHA-256 fingerprint computed over the canonical
typed encoding of only the columns mapped to its route, so changes to
columns used solely by an analytical warehouse do not trigger writes
to a search index. Assuming no hash collisions among distinct column
encodings encountered in operation, a bootstrapped route skips any
live row whose fingerprint matches the stored per-sink digest unless
the key is marked \emph{dirty} or lies inside a pending or active
recovery range after an ambiguous delivery timeout, queue overflow or
single-sink repair (Sections~\ref{sec:delivery}
and~\ref{sec:repair}).

Observing a live row clears any prior absence suspicion for that key,
whereas confirmed absence at the primary follows the route's deletion
policy. On a preserving route, the hub leaves any batch already in
flight to resolve, cancels any unsent waiting update and deletes the
remembered fingerprint so that if the application later reinserts the
same key with identical column values, the next pass propagates the
reinsertion instead of suppressing it as unchanged. On read-mostly pages with no fingerprint or queue changes, the hub
checkpoints its cursor only every few pages to reduce SQLite sync
overhead. It relies on idempotent re-reads of those clean pages
after a crash and commits immediately whenever state changes or a
pass completes.

\subsection{Adding a new sink}

Attaching a new sink to a running hub leaves existing delivery
workers active and schedules an initial full-table recovery scan from
the start of the table for the new route. If the sink joins while a
shared scan is already halfway through keys~1 to~1,000 at key~500,
finishing that partial pass would leave keys~1 to~500 unvisited on
the shared cursor. The hub therefore records the first full pass that
starts after the sink joins so no partial pass can mark bootstrap
complete early, emitting every live row across a clean end-to-end
sweep while established sinks keep skipping unchanged rows.

This bootstrap tracking persists in SQLite across restarts and
distinguishes finishing the source scan from draining the new sink's
work queue and completing any mirror orphan check. Keeping those
milestones separate lets operators monitor how much queued
initial-copy delivery remains after the source scan itself has
wrapped.

\subsection{Optional key-only hints}

When an application updates a row just after the scanner passes its
key, waiting for the next wrap-around scan can delay propagation by
almost a full pass interval. Applications that control writes can
shorten that lag by sending the table name and changed primary key to
the hub after committing. Carrying no column values in the hint keeps
the primary authoritative: even if hints arrive late or out of order,
the hub queries the primary for the current committed row and shares
that single read-back across every attached sink. Below its
configured hint call budget, individual hints trigger immediate point
lookups for low latency, whereas during write bursts the hub
deduplicates pending keys in memory and batches up to one page of keys (256 by default) into a
single primary-key lookup so read-back query rate stays bounded
rather than growing one-for-one with writes.

Because hints add primary reads on demand, can be dropped and may
be absent for uninstrumented writers, direct SQL edits or hard
deletes, background primary-key scanning remains mandatory to ensure
eventual convergence and deletion detection. Rows fetched via hints
pass through the same per-sink fingerprint comparison and durable
queues as scanned pages, without advancing the scan cursor or
crediting initial-copy progress because out-of-order point reads
establish nothing about unvisited keys in surrounding ranges.

%% file: reconciliation/delivery.tex
\section{Per-sink delivery and recovery}\label{sec:delivery}

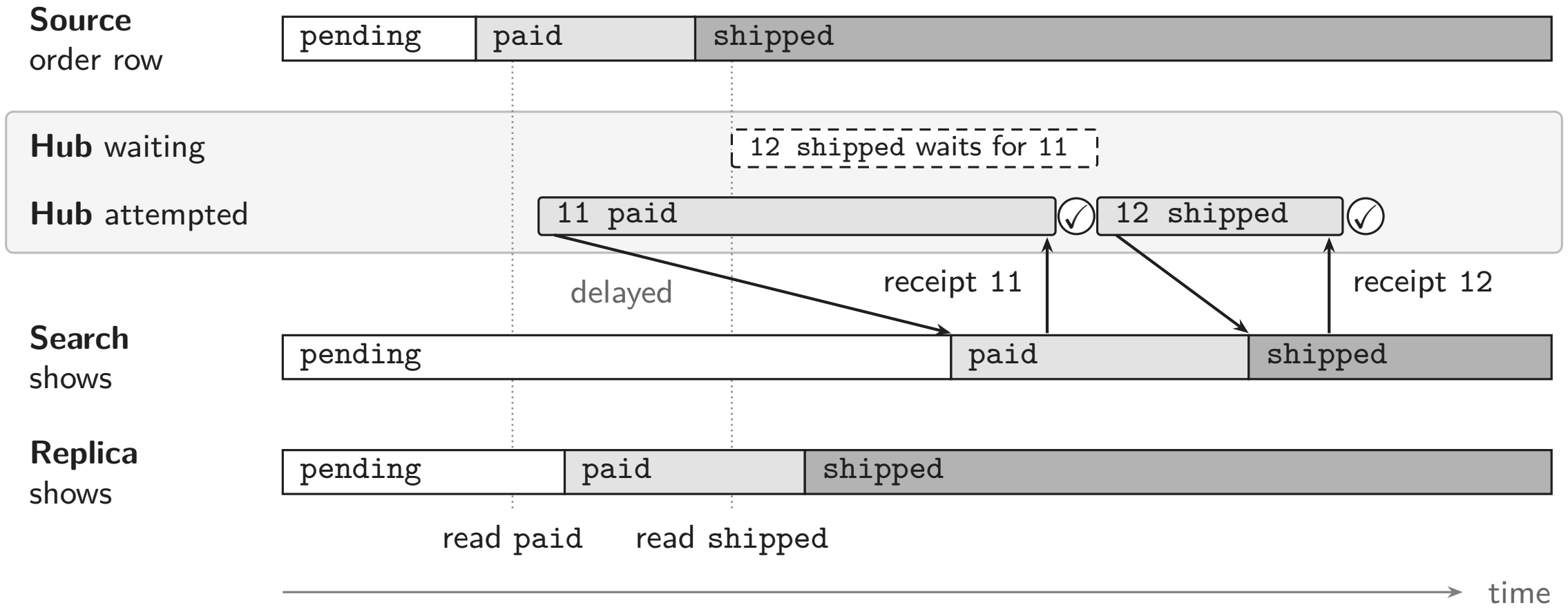
\begin{figure*}[t]
\centering\input{figures/alternatives/successor}\par
\caption{Waiting versus attempted delivery on the search route.
Slot~11 has been sent with \state{paid} and remains unchanged
until resolved. A newer read creates slot~12 with
\state{shipped}, which waits behind slot~11 and sends only
after slot~11 resolves. The relational replica tracks its own
queue independently and can already show \state{shipped}.}
\label{fig:successor}
\end{figure*}

Once a scan or hint lookup records pending work in SQLite, each
sink applies its queued writes over the network while source rows
continue to change. If an order advances from \state{paid} to
\state{shipped} on the primary while OpenSearch has yet to
acknowledge \state{paid}, the hub cannot recall the request
already in flight and must not drop \state{shipped} when that
first call completes. Figure~\ref{fig:successor} traces both
updates through the search queue.

\subsection{Waiting writes and writes already in flight}

Because ZeroCDC replicates current row state rather than
intermediate history, an unsent update in a sink's queue can be
replaced in place whenever a newer read returns a later value for
the same key. Sending \state{paid} and then \state{shipped} when
neither has left the hub would add network and indexing work
without changing the final document. Once a request has been sent,
however, OpenSearch may already have applied it even if its
acknowledgment has yet to arrive, so an in-flight write can no
longer be overwritten locally. In Figure~\ref{fig:successor}, the
hub marks the first batch attempted in SQLite before sending it so
a crash mid-call leaves a durable record of the dispatch. Slot~11
retains \state{paid} while in flight and a later read of
\state{shipped} enters waiting slot~12. Acknowledging slot~11
clears only that slot, allowing slot~12 to send next. Each key
therefore occupies at most one attempted slot and one waiting slot
per sink. A brief configurable delay lets repeated updates to hot
keys coalesce in the waiting slot before dispatch, whereas hints,
repairs and immediate retries bypass that delay so callers and
recovery loops do not wait unnecessarily.

Each source table runs one coordinator alongside an independent
delivery worker per sink. Keeping at most one batch in flight per
worker prevents concurrent requests from racing out of order at a
destination, while per-sink workers keep a slow response from
OpenSearch from delaying PostgreSQL or ClickHouse. The hub tags
each outbound request with its batch identifier and route
configuration so a late reply from an earlier worker cannot clear
a newer batch. It also persists whether post-write readback is
required across a restart. Before sending a batch, the worker
checks that the route is active and that any proposed deletions
satisfy configured safeguards. Sending stays outside the SQLite
transaction so network calls never hold local storage locks.

A confirmed batch retires its attempted writes and runs a
post-write readback whenever verification is required. If a
request fails before leaving the process or a transactional sink
confirms that its write rolled back, the hub knows the sink
remained unchanged and either retries the write or drops it when a
newer waiting value is already queued. A timeout after sending
leaves the remote outcome unknown, so the hub retains the
attempted write for verified recovery
(Section~\ref{sec:ambiguous}). Within an otherwise successful
batch, rows whose values fall outside a sink's domain or fail
readback are recorded separately so one bad row does not block
confirmed sibling writes.

If the hub cannot save an outcome in SQLite, it stops sending
batches to that sink until local storage recovers so in-flight
outcomes are never lost. Transient network faults, HTTP~429 rate
limits and temporary server or compaction errors retry with
backoff (jittered on ordinary sink retries), whereas conditions
that automatic retries cannot resolve safely, including permission
or schema errors, empty-source detections, conflicting
equal-version rows and deletion-limit breaches, hold the route.

\subsection{Timeouts, retries and competing writers}
\label{sec:ambiguous}

When a sent request carrying \state{paid} times out, the sink may
have applied it and lost the acknowledgment or the packet may
still be in transit. Because the timeout alone cannot tell which
happened, the hub keeps the attempted batch unchanged, flags its
outcome as uncertain and marks the affected keys dirty for that
sink. On restart, it applies the same rule to any batch still in
flight. On retry, the hub reads back the affected rows after
writing them. The dirty flags keep those keys eligible for
follow-up checks even if the primary returns the same values,
settling the uncertainty without a full table rescan.

Even a clean readback proves agreement only at the moment of
verification. On sinks that apply unversioned writes, if a retry
of \state{paid} succeeds and the hub then writes \state{shipped},
a delayed network copy of the original \state{paid} request can
still arrive later and overwrite \state{shipped}, since no client
can revoke bytes already handed to the network. Restoring
\state{shipped} then requires a later write after the delayed
request lands. Competing external writers create the same hazard:
whenever an immediate readback disagrees with the value just
written, the hub retires clean rows in the batch and schedules
another visit for the conflicting key. By default, three
consecutive batches with conflicting readbacks hold the route so
the hub does not fight an active external writer indefinitely,
while a clean batch resets the count. An external edit arriving
after readback can still go unseen until the next audit or repair,
which is why an empty delivery queue alone does not guarantee sink
agreement.

\subsection{When a sink falls behind}

If ClickHouse becomes unavailable while PostgreSQL and OpenSearch
remain healthy, repeated changes to an already queued key replace
its waiting value, whereas updates across distinct keys can fill
ClickHouse's queue (2,048 waiting keys by default). Once full, the
hub preserves the queued writes and marks each additional changed
key dirty for ClickHouse so later scans revisit it even if its
primary value stops changing. Only when the local SQLite store
reaches its configured size limit does the hub coalesce excess
dirty keys into key ranges, bounding main-database growth during
prolonged outages.

Coalescing into ranges requires care if another spill occurs
during range recovery. If a running pass has moved past a key when
a new spill adds a range covering that key, widening the current
range in place could let the pass finish without revisiting keys
behind its cursor. Each route therefore keeps two separate
recovery sets: an \emph{active} set for the running pass and a
\emph{pending} set for ranges added mid-pass. Starting a pass
promotes pending into active and clears pending, while finishing
clears only active and starts another pass if pending is
non-empty.

\subsection{Sharing coordinator turns across sinks}

Recovery and repair scans advance one page at a time, rotating
past held or paused routes so an unavailable destination neither
delays healthy sinks nor blocks shutdown. Errors or timeouts while
listing keys from one sink stay isolated to that route without
resetting the shared source connection. Checking for recovery and
repair steps on every coordinator turn keeps hot-key updates from
starving repairs of quiet keys. When a sink queue fills during
recovery, the hub waits briefly for in-flight batches to free
slots before ongoing scans claim them.

Across restarts, transient retry counts stay in memory and reset
on any committed outcome or restart, whereas safety-critical state
including route holds, dirty keys, recovery ranges and in-flight
attempts persists in SQLite. In bounded single-pass mode, the hub
exits only after active repairs finish and every active sink
drains its queue, dirty keys and recovery sets.

%% file: figures/alternatives/successor.tex
{\setlength{\abovedisplayskip}{0pt}\setlength{\belowdisplayskip}{0pt}
\begin{equation*}
\begin{tikzpicture}[zc/canvas,
  lbl/.style={anchor=west, align=left},
  rec/.style={draw=black!88, line width=0.6pt, fill=black!11, rounded corners=1pt},
  msg/.style={->, draw=black!88, line width=0.8pt},
  done/.style={circle, draw=black!88, fill=white, line width=0.6pt, minimum size=3.2mm, inner sep=0pt}]
\path[use as bounding box] (0,1.0) rectangle (15,7.0);
\path[zc/panel] (0.05,4.6) rectangle (14.95,5.95);
\draw[draw=black!45, line width=0.5pt, densely dotted] (4.9,6.44) -- (4.9,2.15);
\draw[draw=black!45, line width=0.5pt, densely dotted] (7.0,6.44) -- (7.0,2.15);
\node[anchor=north] at (4.9,2.12) {read \texttt{paid}};
\node[anchor=north] at (7.0,2.12) {read \texttt{shipped}};
\node[lbl] at (0.15,6.65) {\textbf{Source}\\order row};
\node[lbl] at (0.15,5.6) {\textbf{Hub} waiting};
\node[lbl] at (0.15,4.95) {\textbf{Hub} attempted};
\node[lbl] at (0.15,3.6) {\textbf{Search}\\shows};
\node[lbl] at (0.15,2.5) {\textbf{Replica}\\shows};
\foreach \aa/\bb/\ff/\vv in {2.7/4.55/white/pending, 4.55/6.65/black!11/paid, 6.65/14.85/black!30/shipped} {
  \path[draw=black!88, line width=0.6pt, fill=\ff] (\aa,6.44) rectangle (\bb,6.86);
  \node[zc/lit, anchor=west, inner xsep=0pt] at (\aa+0.16,6.65) {\vv};
}
\foreach \aa/\bb/\ff/\vv in {2.7/9.1/white/pending, 9.1/11.95/black!11/paid, 11.95/14.85/black!30/shipped} {
  \path[draw=black!88, line width=0.6pt, fill=\ff] (\aa,3.39) rectangle (\bb,3.81);
  \node[zc/lit, anchor=west, inner xsep=0pt] at (\aa+0.16,3.6) {\vv};
}
\foreach \aa/\bb/\ff/\vv in {2.7/5.4/white/pending, 5.4/7.7/black!11/paid, 7.7/14.85/black!30/shipped} {
  \path[draw=black!88, line width=0.6pt, fill=\ff] (\aa,2.29) rectangle (\bb,2.71);
  \node[zc/lit, anchor=west, inner xsep=0pt] at (\aa+0.16,2.5) {\vv};
}
% Slot 11 is attempted. Slot 12 exists from the read of shipped and waits behind 11.
\path[rec] (5.15,4.77) rectangle (10.1,5.13);
\node[anchor=west, inner xsep=0pt] at (5.31,4.95) {\texttt{11 paid}};
\path[rec] (10.5,4.77) rectangle (12.85,5.13);
\node[anchor=west, inner xsep=0pt] at (10.66,4.95) {\texttt{12 shipped}};
\path[rec, fill=white, densely dashed] (7.0,5.42) rectangle (10.5,5.78);
\node[anchor=west, inner xsep=0pt, font=\sffamily\fontsize{8}{9.6}\selectfont] at (7.16,5.6) {\texttt{12 shipped} waits for \texttt{11}};
\node[done] at (10.3,4.95) {$\checkmark$};
\node[done] at (13.07,4.95) {$\checkmark$};
\draw[msg] (5.3,4.77) -- (9.1,3.83);
% Below the arrow, between the two dotted read lines and clear of the panel edge (4.6).
\node[text=black!60] at (5.95,4.2) {delayed};
\draw[msg] (10.02,3.83) -- (10.02,4.75);
\node[anchor=east] at (9.92,4.3) {receipt \texttt{11}};
\draw[msg] (10.68,4.77) -- (11.95,3.83);
\draw[msg] (12.72,3.83) -- (12.72,4.75);
\node[anchor=west] at (12.82,4.3) {receipt \texttt{12}};
\draw[->, draw=black!50, line width=0.6pt] (2.7,1.35) -- (14.0,1.35);
\node[anchor=west, text=black!60] at (14.12,1.35) {time};
\end{tikzpicture}
\end{equation*}}

%% file: reconciliation/repair.tex
\section{Three-way audit, drift repair and deletion guards}
\label{sec:repair}

Suppose an order settled at \state{delivered} yesterday so
PostgreSQL, the fingerprint the hub remembers for OpenSearch and
the search index itself all agreed. Overnight, an overdue retry
from a legacy service writes \state{shipped} directly to the
index. When the hub scans the \id{orders} table the next morning,
PostgreSQL still returns \state{delivered}, matching the
remembered fingerprint for OpenSearch, so the hub skips the row.
Every subsequent scan can finish cleanly without errors while
customers keep seeing \state{shipped}.

This gap exists because three distinct states govern each key and
sink: the authoritative row at the primary, the fingerprint the
hub remembers for that sink and the value the sink returns to
readers. Ongoing source scans compare only the first two so they
can skip unchanged rows, leaving any corruption or out-of-band
edit that originates at the sink invisible until the destination
itself is queried.

\subsection{Finding and repairing drift}

An operator can inspect downstream agreement without changing data
by running a read-only \emph{audit} against one or more sinks over
a key, a key list, a range or the whole table. For the order
above, where the primary and remembered fingerprint agree on
\state{delivered} while OpenSearch returns \state{shipped}, the
audit records one sink value mismatch with zero baseline
differences and samples the key. Across its scope, an audit counts
and samples missing rows, wrong values, extra sink rows on mirror
routes, fingerprint differences against the source and
uncomparable rows, along with an estimate of how many deletions a
mirror repair would require. Because it modifies no
source rows, local hub records or logical sink rows, operators can
gauge drift and deletion volume before authorizing writes.

Repairing the drift uses an on-demand \emph{Refresh}. For a single
key on OpenSearch, the hub re-reads the primary, compares the live
row against the indexed document, queues \state{delivered}, waits
for search visibility and verifies readback. A whole-table
\emph{Refresh} runs the same check page by page. If a million-row
table has only a hundred drifted entries at a sink, the hub
inspects both sides yet rewrites just those hundred when no other
updates or conflicts are pending. Sink writes therefore scale with
drift rather than table size.
Under active replication, a matching sink value is safe to skip
only when no older update is waiting or in flight (which could
land afterward and overwrite the matching row) and no concurrent
queue change invalidated the comparison. Otherwise the hub queues
the current source value for verified delivery.

The hub records a repair request in SQLite before acknowledging it
and accepts only source reads started after that commit so a
repair never relies on a page captured before the request arrived.
Repeating a request identifier with matching table, sinks and keys
attaches to the running job for safe client retries, whereas
reusing it with different parameters fails. Repairs advance one
page at a time, pause when a sink queue fills and record which
pending writes each sink must finish for the job. Newer updates
can replace a waiting value without clearing the repair's
verification requirement.

Repairing a list of keys says nothing about unvisited gaps between
them. The hub therefore records clean whole-table coverage for a
sink only after a full whole-table \emph{Refresh} finishes with no
unresolved conflicts, excluded rows or deletions awaiting
confirmation. Operators facing unmonitored downstream edits can
also schedule periodic whole-table repairs, though this option
stays disabled by default because three-way sweeps add recurring
read load to each sink.

\subsection{Repairing one sink while the source changes}
\label{sec:force}

Targeted repairs interact subtly with shared scan fingerprints
when source rows change concurrently. Take an order initially at
\state{pending} across PostgreSQL, OpenSearch and the relational
replica, with separate remembered fingerprints per sink. After the
application updates the order to \state{paid} and before the next
shared scan reaches it, an operator runs a \emph{Refresh} on
OpenSearch alone, updating the index to \state{paid} while the
replica remains at \state{pending}. Sharing one fingerprint across
sinks and updating it to \state{paid} would cause the next scan to
skip the replica. Even with per-sink fingerprints, leaving
OpenSearch's fingerprint clean at \state{pending} fails on a
reversal: if the payment is reversed back to \state{pending}
before the next scan, the scan matches \state{pending} against
OpenSearch's old fingerprint and skips the row, leaving the index
stuck at \state{paid}.

Whenever a repair reads a source value that differs from the
repaired sink's remembered fingerprint, the hub therefore marks
that key dirty for that sink while leaving other sinks'
fingerprints unchanged. The dirty flag forces the next shared scan
to recheck the key for that sink regardless of what value the
primary returns then. The same rule applies even when the sink
already holds the newer value and the repair skips the write,
because a later primary reversal back to the pre-repair value
would still collide with the old fingerprint.

Two boundary cases follow the same logic. A live row first
encountered during a repair receives a local record immediately so
the next shared scan still notices if the row disappears
beforehand. On a preserving route, if a repair sees that a tracked
source row has disappeared, the hub cancels any waiting update and
marks the remembered fingerprint dirty. Otherwise, if the sink row
was also removed out of band and the primary later receives an
identical insert, the stale clean fingerprint would make the hub
skip it.

\subsection{Finding keys that disappeared}\label{sec:lost}

A repair visiting only live source rows misses both extra keys
present only at the sink and vanished keys that the hub remembers
even though neither database currently holds them. The latter
occurs when the hub observes a row while a sink is unavailable and
the application deletes that row before the sink recovers, leaving
both databases without the key. If recovery finished without
revisiting that remembered fingerprint, a later identical insert
at the primary could match the stale fingerprint and be skipped,
leaving the sink missing the row. Storing a full copy of the
earlier source row instead of a hash would leave the same bug,
because comparing the re-inserted row against the stored copy
would still report no source change even though the sink never
applied the first insert.

Range repair and recovery therefore merge primary keys with the
sink's remembered keys (including dirty entries) in bounded pages.
On mirror routes, they also fold in paged listings of live sink
keys. The hub seeks directly to the start of the requested range,
includes the lower endpoint even at the minimum representable
domain value and on mirror routes checks sink keys above the
largest live source key when they fall inside the range. A
read-only audit compares source rows, sink rows and remembered
fingerprints (plus mirror keys) without changing local state. By
contrast, repair and recovery revisit outstanding keys before
clearing stale fingerprints or dirty flags.

\subsection{Finding orphan rows in a sink}

A sink can also hold an orphan row that never existed at the
primary, such as key~999 left by a side import. Because the hub
never saw key~999 at the source, no primary scan or remembered-key
merge can discover it. Mirror scans catch such rows by listing
keys directly from the sink, yet finding key~999 there only
triggers verification rather than immediate removal: a concurrent
insert may have landed behind the primary scan cursor or a
restricted view may hide a live row~\cite{rfc6578_systems}, so the
hub runs a fresh primary-key lookup for every unmatched sink key.

If the primary returns the row, the hub updates the sink with its
current values, whereas any incomplete or failed lookup fails
closed without authorizing a deletion. Preserving routes skip sink
key listing so external sink rows stay untouched. During mirror
Bootstrap and full-table recovery, primary pages merge online with
sink key pages so each key receives one decision per page.

\subsection{Deletion safeguards}\label{sec:delete}

Deleting without source-log access carries two hazards. First,
unlike a commit log that orders every delete ahead of a later
re-insert of the same key, a negative lookup proves only that the
key was absent when queried, so a concurrent re-insert while the
delete is in flight can briefly remove the re-created row until a
later scan or hint restores it. Second, a broken source filter,
permission drop or wrong endpoint can make many live rows look
absent at once, turning immediate mirror deletes into widespread
data loss. ZeroCDC therefore enforces three safeguards on mirror
routes.

\textbf{Dedicated sinks and deletion limits.} Mirror deletions
require a dedicated target that overlaps no other configured
source or sink, paired with at least one deletion cap: a per-pass
row-count limit, a per-pass percentage limit measured against the
route's pre-pass remembered key count (so sink-only orphans absent
from the baseline do not inflate the denominator) or a
non-renewing cumulative removal allowance (additionally required
on OpenSearch and ClickHouse mirror routes). Cumulative allowances reserve budget on first
dispatch, refund it only when a non-uncertain request was never
sent or rolled back cleanly and never double-charge retries.
Because limits are checked per outbound batch rather than
buffering a full pass in memory, any batch that would cross a
limit holds the route before dispatch while earlier in-budget
batches may already have applied, as demonstrated in
Section~\ref{sec:v2http}.

\textbf{An empty source.} A whole-table read returning zero rows
can indicate accidental truncation, lost permissions or a
misconfigured endpoint rather than an intended wipe. The hub
therefore records a persistent empty-source hold before comparing
rows or dispatching deletes, unless an operator explicitly allows
empty deletions on an atomic source.
Clearing that hold requires observing a fresh non-empty primary
read.

\textbf{Confirming a deletion twice.} On non-atomic sources whose
point lookups do not share one snapshot, empty-table overrides are
disallowed. Every mirror removal also requires two consecutive
negative lookups in distinct passes so a transient inconsistency
cannot trigger deletion. Any intervening live read immediately clears the earlier
suspicion.

%% file: reconciliation/adapters.tex
\section{Storage engine adapters}\label{sec:adapters}

Sources and sinks differ in primary-key ordering, partial updates,
query visibility and deletion history. A relational destination
may hold local columns that replicated updates must preserve,
OpenSearch separates write acknowledgment from search refresh and
ClickHouse stores immutable row versions beneath a deduplicating
view. ZeroCDC isolates these differences in source and sink
adapters that uphold the hub's ordering, fingerprinting and
verification contracts.

\subsection{Relational sources and row comparison}

Merging paged source reads with SQLite's remembered keys requires
identical primary-key ordering in both stores, since any mismatch
makes a shared cursor refer to different key ranges. The reference
implementation supports signed 64-bit integers, UUIDs and
byte-ordered UTF-8 text keys, checking text collations at startup
because locale rules or trailing-space padding can invert byte
order or collapse distinct byte strings into one key.

Because different engines format dates, decimals and JSON
differently, the hub converts copied columns into a canonical
representation before hashing so equal logical values produce
identical fingerprints while a missing row stays distinct from a
row containing nulls. ZeroCDC supports eight canonical types:
64-bit integers, UTF-8 text, booleans, dates, UTC microsecond
timestamps, lowercase UUIDs, exact decimals and canonical JSON
preserving numeric precision and sorted object keys. Values
outside a sink's domain are isolated per key without stopping the
scan.

On PostgreSQL, the source adapter supports partitioned tables and
omits physical column positions from the route signature so adding
an unmapped column on the primary does not interrupt active
routes. On managed cloud services (such as RDS, Aurora, Cloud SQL
and Supabase) where system control identifiers are restricted,
target non-overlap checks fall back to normalized endpoint and
relation identity. On MySQL, the adapter sets a UTC session time
zone, checks InnoDB base-table identity and requires byte-ordered
non-padding collations. Both SQL adapters connect to a primary by
default and permit read replicas only when explicitly configured,
since replica lag can make hint readbacks and absence lookups
observe stale state. Steady-state reads run in repeatable-read
transactions under client timeouts (plus local statement and lock
timeouts on PostgreSQL) so queries do not stall behind blocked
DDL. Off loopback, connections require TLS by
default and allow plaintext only when explicitly configured for
private networks.

\subsection{PostgreSQL destinations}

A destination PostgreSQL table may hold locally maintained
columns, such as an internal annotation, alongside replicated
columns. To leave local data intact on update, the PostgreSQL sink
adapter names mapped columns explicitly in its batched upserts,
requiring a database default (or an identity or generated
definition) on any unmapped non-null column for initial inserts because the adapter never invents unmapped values.
Foreign keys, check constraints, secondary indexes and triggers
are permitted, with failures reported on the offending batch. When
post-write verification is active (during \emph{Refresh},
recovery, uncertain retries and strict readback), the adapter
opens a fresh read-committed transaction after the write lands.
Readback then sees the state visible to other readers, including
changes from destination triggers or concurrent writers.

\subsection{When an OpenSearch update becomes visible}

OpenSearch buffers writes in memory until the next segment refresh
exposes them to search queries. A bulk update can therefore
acknowledge before search sees the new document, even though a
realtime lookup by identifier already returns it. Ongoing replication proceeds after bulk acknowledgment to
avoid forcing segment refreshes on every batch, whereas verified
\emph{Refresh}, recovery and strict-readback deployments wait for
index refresh before reading documents back. Mirror scans and
audits likewise refresh the index before listing keys so recent
writes are not missed. Because refreshing requires the
corresponding OpenSearch privileges and exposes unrelated buffered
updates, a read-only mirror audit leaves logical documents
unchanged while still refreshing pending index segments.

Each OpenSearch route stores the primary key both as the document
identifier for point writes and lookups and as a sortable field
for ordered key enumeration, checking at startup that the target
names a concrete index rather than a write alias that could span
multiple indices. Mirror routes replace full documents in bulk.
Preserving routes send partial updates with explicit JSON nulls so
unmapped fields survive, then check field presence separately from
nulls on readback. Rate-limit and temporary shard
errors retry with backoff, version conflicts on preserving routes
and readback mismatches schedule another visit for the key and
structural mapping errors hold the route.

\subsection{ClickHouse versioned views}\label{sec:click}

Because synchronous row-level mutations are costly in
column-oriented MergeTree storage, the ClickHouse adapter appends
immutable rows to MergeTree or \id{ReplacingMergeTree} tables
ordered by primary key and a positive 64-bit
version~\cite{clickhouse2024}, listing destination columns
explicitly on insert. Each appended row records the copied
columns, the version and a deletion flag, while startup checks the
catalog and runs a zero-row query against the configured view.

Because background merges run asynchronously, multiple versions of
an order can coexist at query time. If version~1 holds the live
row and version~2 records its deletion, filtering out deleted rows
before choosing the latest version returns version~1 and
resurrects the order. The current-state view therefore selects the
entire row at the highest version, including its deletion flag,
via tuple-wide \id{argMax} and discards the result afterward only
if that winning row is a deletion. Selecting each column
independently at its own maximum version could combine fields
across rows sharing a version, so the view pairs tuple-wide
\id{argMax} with a uniqueness check that rejects conflicting rows
at equal versions.

At startup the adapter reads the highest stored version across
live and deleted rows so new writes start strictly above existing
history. If an external writer inserts a higher version on a
preserving route, readback retires clean rows in the batch,
advances the version counter past the external version and marks
conflicting keys dirty for another visit (holding the route if
conflicts repeat across consecutive batches). On mirror routes
where the hub is expected to be the sole writer, unexpected higher
versions, conflicting equal-version rows, broken view queries and
version exhaustion hold the route immediately. Retaining versioned
tombstones resembles state-based CRDT
semilattices~\cite{crdt2011}, except one hub assigns versions and
physical compaction relies on ClickHouse background merges and
retention rules.

\subsection{Key-value and HTTP sources}

Beyond SQL databases, any source store can participate if it
supplies complete primary-key-ordered listings and point lookups.
Key-value stores whose cursor iteration is unordered (such as
\id{SCAN} in Redis) cannot support paged absence inference
directly and require an ordered key index or gateway wrapper that
supplies those operations. Our reference key-value adapter uses
the \id{etcd} v3 HTTP/JSON gateway over a configured key prefix,
encoding signed 64-bit integer keys as sign-shifted fixed-width
hexadecimal strings (alongside UUID and text suffixes) so
lexicographic byte order matches primary-key order. It requests
linearizable reads, checks that the cluster identifier is
unchanged and batches point lookups at a pinned revision. It
retries on compaction or transient errors and holds the route on
cluster replacement or malformed keys.

The HTTP/JSON source adapter queries key-ordered endpoints under a
32~MiB response cap and checks a source-lineage field and an
explicit boolean completeness flag in every JSON page and lookup
reply. Unlike RFC~8785~\cite{rfc8785}, which assumes IEEE~754
double-precision numbers, the adapter preserves exact JSON numeric
tokens without floating-point conversion so 64-bit integers and
exact decimals never lose precision. Transient HTTP~408,
429~\cite{rfc6585} and 5xx responses retry, with HTTP~429 honoring
\id{Retry-After} delays~\cite{rfc9110} up to 60~s. When an
endpoint reports non-atomic point lookups, mirror routes disallow
empty-table deletion overrides and require two consecutive
negative passes before deleting (Section~\ref{sec:delete}).
Because a read-only client cannot audit server-side filtering, the
completeness flag remains a server trust assumption: an omitted
live row in a response marked complete is indistinguishable from a
deletion.

%% file: reconciliation/migration.tex
\section{Rollout and resource sizing}\label{sec:migration}

Migrating a service that already writes to both a primary
database and a downstream store such as a search index
requires accounting for more than the code in the request
handler. Background retry queues or older worker processes
may still hold pending updates for the sink whose delayed
arrival would overwrite newer copied rows without changing
the primary. For a new deployment, starting with one table and a
dedicated validation target lets teams check representative
queries and primary read load before switching readers.
Teams migrating an existing sink in place can run a
read-only \emph{audit} first to measure missing rows,
incorrect values and (on mirror routes) extra keys before
attempting any repair.

Before handing write ownership of an existing sink to the
hub, operators should retire earlier writers and drain
outstanding retries so delayed dual writes cannot race
ongoing delivery. Starting under the default
\emph{preserve} policy avoids deleting sink rows while
target ownership is still being verified, after which a
\emph{Refresh} repairs changes that reached the sink during
the transition. Enabling \emph{mirror} deletions later
requires confirming both that the source owns the dedicated
target and that the deletion count predicted by
\emph{audit} fits within the route's configured safeguards.

\subsection{Restarting the hub and losing its local state}

Restarting the hub with its SQLite database intact preserves
pending writes, remembered fingerprints, deletion
allowances and recovery progress. Because a crash during a
request leaves no local record of whether the sink applied
that batch before the process exited, the hub marks any
surviving attempt uncertain and verifies readback on retry.
An operator command can clear a route hold and reset its
conflict count once the underlying fault is fixed. By
contrast, an exhausted deletion allowance requires an
explicit budget decision and an empty-source hold clears
only after a non-empty primary read.

Losing the SQLite database erases the hub's record of what
it has already observed, which writes remain unfinished and
how much deletion budget has been spent, so a normal
startup refuses to create a missing store without explicit
initialization. Restoring an older backup of the store
carries a similar risk because stale fingerprints can cause
scans to skip rows changed after the backup while outdated
queues or counters replay superseded writes or re-spend a
deletion allowance. Since an older SQLite file remains
structurally valid on disk, the hub cannot detect a
filesystem rollback automatically, so operators recovering
from a lost or restored store should stop any earlier hub
instance, reinitialize local state for the authorized
target scope and perform a fresh initial copy.

\subsection{Scan cadence and local storage}

Background scanning meets a staleness bound only when the
hub can revisit the table inside that interval, trading
faster scan rates against extra primary read load. To keep that load
predictable, the hub throttles background scans under
per-table and global call-rate and byte-rate limits. Its
byte meter estimates decoded row payload sizes rather than
physical disk reads, buffer-pool misses or database CPU
usage, so database-side resource limits remain advisable on
shared primaries. When operators configure a dedicated call
budget for key-only hints, those hint lookups follow that
call budget and bypass the background scan's byte meter.

In an idealized serialized-row model with \(N > 0\) stable
rows of at least \(w\) bytes each, pages of \(L\) rows are
read under caps of \(c\) calls per second and \(b\) decoded
bytes per second. With no missing remembered keys, the
minimum delay in seconds after a page of \(n\) rows
(including framing overhead) is
\[
  s(n) = \max\{1/c,\ (n(w+1)+1)/b\}.
\]
Across \(P = \lceil N/L \rceil\) pages, the final page
cannot start earlier than \(1/c + (P - 1)s(L)\), after
which the larger of the final page's delay and the
configured pause separates consecutive pass starts. At
defaults of 256 rows per page, 10 calls per second, 8~MB
per second and a 60-second pause, scanning 2.5~million
2,000-byte rows takes at least 1,036 seconds between pass
starts (and at least 9,825 seconds at 25~million rows).

Local fingerprint storage grows linearly with key count
\(N\) and sink count \(R\), independent of source row
width once rows are hashed. Raw 32-byte SHA-256 digests
occupy \(D_{\text{digest}} = 32NR\) bytes: 80~MB for one
sink at 2.5~million rows (240~MB across three sinks,
400~MB across five) and 800~MB for one sink at 25~million
rows, exceeding the default 409.6~MiB main-database limit
(80\% of a 512~MiB store budget). Multi-million-row
deployments across several sinks therefore require raising
the store budget and keeping extra disk headroom because
SQLite applies its journal limit on WAL reset rather than
capping active WAL growth. In our three-sink, 100,000-row,
17-column benchmark (Section~\ref{sec:v2bench}), the
compacted store used 15.97~MB post-shutdown (159.7~B per
source row) and 20.54~MB live with 4.57~MB of active WAL
frames. On ClickHouse, a full-table recovery pass over
\(N\) rows appends up to \(N\) new versioned tuples, so
uncompacted capacity for \(H\) additional tuples fits at
most \(\lfloor H/N \rfloor\) full rewrites between
background merges.

%% file: reconciliation/evaluation.tex
\section{Evaluation}\label{sec:eval}

Our evaluation examines four operational questions. First,
we compare ZeroCDC with a durable source-only snapshot
differencing baseline to measure local storage overhead,
update latency and what each approach detects when a sink
drifts independently of the primary. Second, we measure how
scan duration and SQLite storage grow with table size and
how much load background scans and key-only hints place on
the primary under moderate and saturated write traffic.
Third, we pause one of three sinks during active updates to
test per-sink queue isolation and catch-up coalescing.
Fourth, a rate-limited HTTP source experiment exercises
two-pass deletion confirmation and per-pass deletion caps.

\subsection{Experimental setup}\label{sec:eval-setup}

All runs executed on an Apple M2 Max host (96~GiB RAM,
Darwin arm64, 12 Linux VM CPUs and 41~GiB VM memory)
against local Docker database containers, with raw sample
distributions recorded in the companion benchmark logs.
The source PostgreSQL~17 container was pinned to CPUs~0
and 1 with \id{pg\_stat\_statements} enabled, while a
separate destination PostgreSQL container, OpenSearch and
ClickHouse were pinned to CPUs~2 to 9. Release hub and
benchmark binaries (Rust~1.98.0) ran on the host over
loopback against a 17-column \id{orders\_bench} table (one
64-bit integer primary key and 16 payload columns across
integers, exact decimals, text, UUIDs, booleans, dates,
timestamps and a nested \id{JSONB} document averaging
280~B, fill factor~85, a nullable shipping-address text
column with 5\% nulls and two secondary indexes). At
100,000 rows, mean PostgreSQL tuple width is 589.8~B and
total relation size is 82.8~MB (74.5~MB heap plus
indexes).

These measurements come from a single local container setup
built to isolate protocol behavior rather than to claim
general production latencies. Because the processes and
containers share one host, communicate over loopback and
operate on an
82.8~MB relation that fits in memory caches, the runs omit
wide-area network round-trips, cold buffer-pool misses and
storage I/O contention. Real deployments vary in row width,
secondary indexes, scan rate and spare primary CPU, so
these measurements should be repeated on the target
workload before choosing a scan rate or enabling hints on
every write.

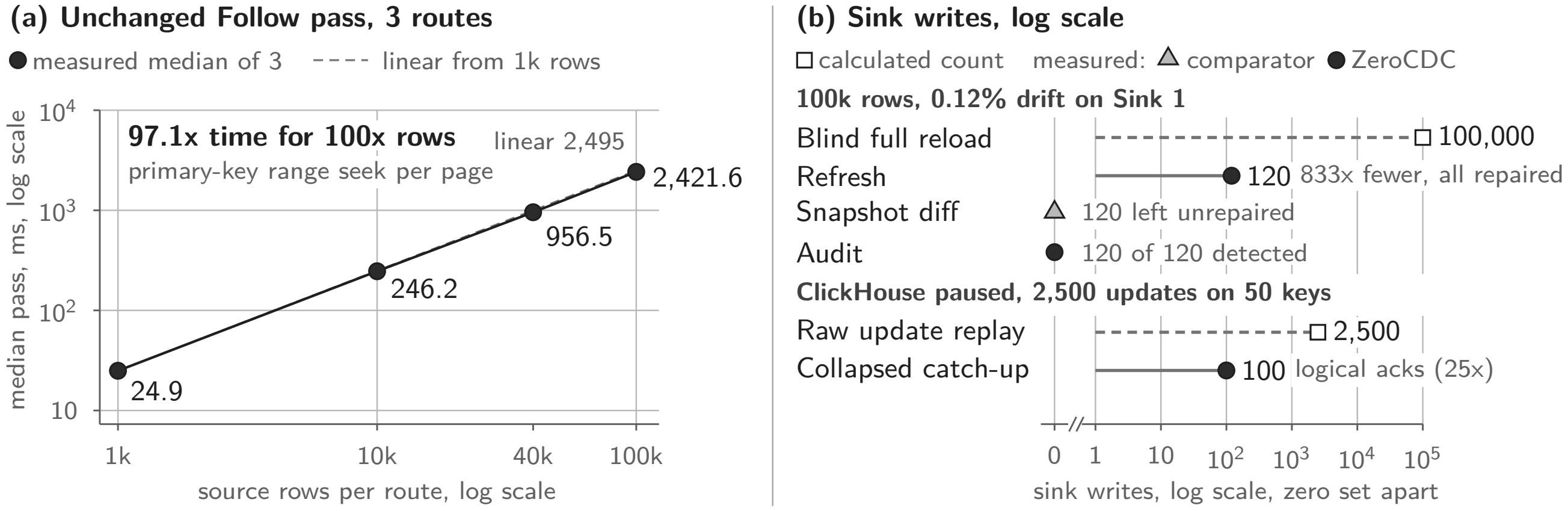
\begin{figure*}[t]
\centering\input{figures/v2-eval}\par
\caption{Principal measurements from the local Docker
evaluation. (a)~Median unchanged three-sink Follow pass time
from 1,000 to 100,000 rows across three column subsets (16,
10 and 6 payload columns), growing 97.1x over a 100x row
increase. (b)~Destination writes (log scale, zero set apart):
open squares denote calculated full-write counts, gray
triangles denote the measured source-only snapshot-diff
baseline and solid circles denote ZeroCDC. Read-only audit
detects all 120 silent discrepancies with zero writes,
\emph{Refresh} repairs them in 120 logical writes and
ClickHouse catch-up combines 2,500 updates into 100 logical
acknowledgments.}
\label{fig:v2eval}
\end{figure*}

\subsection{Silent drift and in-place repair}\label{sec:v2drift}

Table~\ref{tab:h2h} and Figure~\ref{fig:v2eval}(b) compare
ZeroCDC with a durable SQLite source-only snapshot-diff
implementation across 100,000 17-column rows feeding two
PostgreSQL sinks (500~calls/s limit, 1,024-row pages),
where the baseline persists the previous source dump
locally to diff successive primary reads.

\begin{table}[t]
\centering\footnotesize
\setlength{\tabcolsep}{3pt}
\caption{ZeroCDC versus a durable source-only snapshot-diff
implementation (100,000 17-column rows, two PostgreSQL sinks,
three-trial median on the quiet pass and single runs
otherwise).}
\label{tab:h2h}
\begin{tabularx}{\linewidth}{@{}L{1.85cm}L{2.80cm}Y@{}}
\toprule
Scenario & ZeroCDC & Source-only snapshot diff\\
\midrule
Quiet pass & 1,791.89~ms, 0 writes & 494.83~ms, 0 writes\\
\addlinespace[1.5pt]
Two-key update & 6.89~ms (hinted), 4 writes & 438.64~ms (full cycle), 4 writes\\
\addlinespace[1.5pt]
Audit (0.12\% drift) & 5,253.46~ms, 0 writes, 120 of 120 found & 638.53~ms, 0 writes, 0 of 120 found\\
\addlinespace[1.5pt]
Repair after audit & 5,988.62~ms, 120 writes (Sink~1), 0 (Sink~2), agrees & \textbf{120 unrepaired} (no sink read)\\
\addlinespace[1.5pt]
Store footprint & 13.05~MB post (130.50~B/row) & 58.58~MB post (585.81~B/row, 4.49x)\\
\bottomrule
\end{tabularx}
\end{table}

On an unchanged table, the source-only snapshot diff
completed faster (494.83~ms versus 1,791.89~ms for
ZeroCDC's paged scan, with zero sink writes in either arm)
because streaming the table in a single query avoids
per-page transaction setup and rate-limiter checks at the
cost of an unthrottled full-table read. Storing complete
source rows for comparison occupied 58.58~MB compacted
(117.52~MB live with active WAL), whereas ZeroCDC stored
per-sink fingerprints in 13.05~MB post-shutdown (18.34~MB
live), requiring 4.49 times less compacted local storage.
When two primary rows changed after a quiet pass, both arms
issued four total writes: given writer hints, ZeroCDC
looked up the two keys directly and updated both sinks in
6.89~ms (without hints it would wait for its paged scan),
whereas the snapshot diff ran another full-source cycle in
438.64~ms.

To test downstream drift, we modified Sink~1 directly
without touching the primary or Sink~2, corrupting 40
decimal amounts, 30 order statuses and 30 nested \id{JSONB}
documents while inserting 20 orphan rows. Because the
primary still matched its saved snapshot, the source-only
diff reported zero changes in 638.53~ms and left all 120
discrepancies in Sink~1. By inspecting both the primary and
the live sinks in pages, ZeroCDC's read-only three-way
\emph{audit} found all 120 discrepancies in 5,253.46~ms
with zero writes, after which \emph{Refresh} restored
agreement in 5,988.62~ms using 120 logical writes to
Sink~1 and none to Sink~2. Reading the destination traded
multi-second inspection time for an 833.3-fold write
reduction versus a calculated 100,000-row full rewrite of
Sink~1 (not executed). Blind upserts would also leave the
20 orphan rows behind. A
follow-up audit confirmed agreement on all 100,000 source
rows at both sinks.

\subsection{Shared scans, hints and primary load}\label{sec:v2bench}

Across four table sizes from 1,000 to 100,000 rows feeding
three sinks with distinct column subsets (16, 10 and 6
payload columns), median unchanged Follow pass time grew
97.1x over a 100x increase in rows, reaching 2,421.6~ms
at 100,000 rows (Figure~\ref{fig:v2eval}(a)). Compacted
three-sink SQLite storage grew from 2.08~MB at 10,000 rows
(6.46~MB live) to 15.97~MB at 100,000 rows (159.7~B per
source row, 20.54~MB live). Under caps of 100~calls/s
and 8~MB/s across 391 pages of 256 rows, the byte limit
held the pass to 46.2~pages/s (6.01~MB/s estimated
effective decoded throughput, 8.47~s total). Separately,
\id{pg\_stat\_statements} on an eight-page, 512-row pass
recorded 45 SQL statements across nine five-statement read
transactions (one initial upper-bound query plus eight
pages, each executing transaction boundaries, two local
timeouts and one \id{SELECT}).

\begin{table}[t]
\centering\footnotesize
\caption{Primary database impact across counterbalanced six-leg
runs (8~s per leg, eight writers updating five columns on
100,000 rows, two-core PostgreSQL primary feeding three sinks,
20~pages/s scan budget and 500~calls/s hint budget).}
\label{tab:load}
\begin{tabular*}{\linewidth}{@{\extracolsep{\fill}}lrrrr@{}}
\toprule
Hub mode & TPS & Commit p50/p95 & CPU & RO SQL\\
\midrule
\multicolumn{5}{@{}l}{\emph{Moderate traffic (1,000~TPS offered)}}\\
\addlinespace[1pt]
Hub stopped & 999.7 & 0.48 / 0.74~ms & 5.8\% & 0~ms\\
Scan only & 999.8 & 0.54 / 1.05~ms & 7.9\% & 125~ms\\
Scan + hints & 999.8 & 0.74 / 1.99~ms & 15.1\% & 296~ms\\
\midrule
\multicolumn{5}{@{}l}{\emph{Peak throughput (eight unthrottled writers)}}\\
\addlinespace[1pt]
Hub stopped & 10,416 & 0.73 / 1.08~ms & 41.2\% & 0~ms\\
Scan only & 7,973 & 0.91 / 1.65~ms & 38.9\% & 201~ms\\
Scan + hints & 6,692 & 1.05 / 2.14~ms & 39.2\% & 404~ms\\
\bottomrule
\end{tabular*}
\end{table}

Table~\ref{tab:load} reports the primary load on the
two-core PostgreSQL container under moderate traffic and
under writer saturation. At an offered rate of 1,000
transactions per second, spare primary capacity remained
available, so all three configurations sustained 999.7 to
999.8~TPS and absorbed the extra reads in CPU and latency.
Two-core CPU rose from 5.8\% with the hub stopped to 7.9\%
under background scanning and 15.1\% with a hint on every
commit, lifting p95 commit latency from 0.74 to 1.05 and
1.99~ms. During the hinted leg, the hub combined an average
of 4.6 keys across 217.5 hint lookups per second alongside
18.7 background scan queries per second.

Removing the writer rate limit exposed the ceiling
throughput cost when unthrottled writers compete directly
with read-backs on two primary cores. Eight unthrottled
writers processed 10,416 transactions per second with the
hub stopped, 7,973 with scanning enabled (a 23.5\%
reduction) and 6,692 with scanning plus per-write hints (a
further 16.1\% reduction relative to scanning alone,
totaling 35.8\% below the stopped baseline). Under this
write rate, deduplication combined bursts to an average of
247.1 keys across 12.8 hint lookups per second, yet
read-only SQL time on the primary still rose from 201 to
404~ms per 8~s leg because batching reduces query
round-trips while PostgreSQL still has to retrieve the
requested rows on every lookup.

To measure end-to-end hinted visibility, we started a timer
after each source update committed, sent its key to the hub
and polled each sink until it returned the new revision.
Across 30 updates during an active background scan, median
visibility was 7.7~ms for a realtime OpenSearch document
lookup, 9.0~ms for PostgreSQL and 26.4~ms for ClickHouse
(versus 7.3, 9.5 and 26.2~ms with a 60-second inter-pass
interval). Those OpenSearch figures query by document
identifier, which sees acknowledged writes before search
segment refresh: a separate 30-trial breakdown measured
medians of 2.79~ms for bulk acknowledgment, 3.85~ms from
write submission to realtime document visibility and
1,008~ms for a verified write waiting on index refresh
before readback. On PostgreSQL, verified write latency
(write plus post-commit readback) stayed flat across a
100x target-table increase (2.71~ms single-row median at 100 rows versus
2.81~ms at 10,000 rows and 87.8~ms for a 4,096-row
verified batch) because readback probes only the written
primary keys.

\subsection{Sink outage isolation}\label{sec:v2outage}

Across 10,000 rows replicated to OpenSearch, PostgreSQL and
ClickHouse, we paused the ClickHouse container while the
application issued 2,500 updates across 50 keys. Those 50 hot keys stayed well under the 2,048-key queue cap
without spilling to dirty-key scans, so ClickHouse held at
most 50 attempted and 50 waiting writes (7.00~MB peak local
store). Across 20 timed probes during the pause, OpenSearch
(10.55~ms median and 14.26~ms p95 realtime document lookup)
and PostgreSQL (11.85~ms median and 13.60~ms p95) kept
receiving updates. Once ClickHouse resumed, the hub drained its queue
in 58.4~ms using 100 logical recovery acknowledgments,
combining the 2,500 updates by a calculated factor of 25
(Figure~\ref{fig:v2eval}(b)). A subsequent three-sink audit
completed in 2.31~s (2.37~s combined from resume) and
confirmed agreement on all 10,000
rows across all three sinks.

\subsection{Rate-limited HTTP source and deletion limit}\label{sec:v2http}

Our final experiment replicated 10,000 merchants from a
non-atomic HTTP/JSON endpoint (200 rows per page, 5\%
per-pass deletion limit) into PostgreSQL. During
bootstrap, two injected HTTP~429 responses triggered
one-second \id{Retry-After} waits before loading all
10,000 rows in 3.30~s. Removing 10 merchants exercised
two-pass deletion confirmation: the first pass recorded
their absence without deleting any rows and the second
pass removed all 10 rows (9,990 retained).

Removing another 1,500 merchants from the source tested the
cumulative per-pass deletion guard. After the first pass
recorded the 1,500 missing keys as suspect, the second pass
computed a deletion limit of 499 rows
(\(\lfloor 9,990 \times 0.05 \rfloor\)) from the pre-pass
remembered key count and sent two 200-row delete batches
within budget. Because sending the third 200-row batch
would have raised cumulative removals to 600, the hub held
the route before dispatching it, leaving 9,590 rows at the
destination and keeping the remaining 1,100 proposed
deletions blocked for operator review.

%% file: figures/v2-eval.tex
{\setlength{\abovedisplayskip}{0pt}\setlength{\belowdisplayskip}{0pt}
\begin{equation*}
\begin{tikzpicture}[zc/canvas]
% Values: benchmarks/observations/v2-bench.ndjson (17-column public.orders_bench).
% Panel (a): unchanged Follow pass, 3 routes, 3 projections, log-log axes.
% x: rows in thousands, 1k at 1.2, 2.85 cm per decade. y: 10 ms at 0.7, 1.1 cm per decade.
% pgfmath stops at 16383, so rows enter in thousands and writes enter as log10 exponents.
\def\ax#1{1.2+log10(#1)*2.85}
\def\ay#1{.7+(log10(#1)-1)*1.1}
\tikzset{zc/ref/.style={densely dashed, draw=black!55, line width=.6pt},
  zc/group/.style={zc/txt, font=\sffamily\bfseries\fontsize{8}{9.6}\selectfont, text=black!75},
  % Panel (b) marks: three shapes so calculated counts never read as measurements.
  zc/calc/.style={rectangle, draw=black!88, fill=white, line width=.6pt, minimum size=4.6pt, inner sep=0pt},
  zc/cmp/.style={regular polygon, regular polygon sides=3, draw=black!88, fill=black!28,
    line width=.6pt, minimum size=7pt, inner sep=0pt},
  zc/calcbar/.style={densely dashed, draw=black!55, line width=1pt},
  zc/measbar/.style={draw=black!55, line width=1pt},
  zc/leg/.style={zc/note, zc/txt, text height=1.5ex, text depth=.4ex}}
\node[zc/txt, zc/head] at (0,5.0) {(a) Unchanged Follow pass, 3 routes};
\node[zc/solid] at (.1,4.55) {};
\node[zc/note, zc/txt] at (.25,4.55) {measured median of 3};
\draw[zc/ref] (3.35,4.55) -- (3.95,4.55);
\node[zc/note, zc/txt] at (4.1,4.55) {linear from 1k rows};
% Decade guides.
\foreach \j/\lab in {0/10,1/10\textsuperscript{2},2/10\textsuperscript{3},3/10\textsuperscript{4}}{
  \draw[zc/guide] (1.0,{.7+\j*1.1}) -- (7.15,{.7+\j*1.1});
  \draw[zc/rule] (1.0,{.7+\j*1.1}) -- (.93,{.7+\j*1.1});
  \node[zc/note, anchor=east] at (.88,{.7+\j*1.1}) {\lab};
}
\foreach \r/\lab in {1/1k,10/10k,40/40k,100/100k}{
  \pgfmathsetmacro{\xr}{\ax{\r}}
  \draw[zc/rule] (\xr,.55) -- (\xr,.48);
  \node[zc/note, anchor=north] at (\xr,.43) {\lab};
}
\foreach \r in {1,10,100}{
  \pgfmathsetmacro{\xr}{\ax{\r}}
  \draw[zc/guide] (\xr,.55) -- (\xr,4.0);
}
\draw[zc/rule] (1.0,.55) -- (7.15,.55);
\draw[zc/rule] (1.0,.55) -- (1.0,4.0);
\node[zc/note] at (4.05,-.2) {source rows per route, log scale};
\node[zc/note, rotate=90] at (.1,2.35) {median pass, ms, log scale};
% Linear reference anchored at 1k: 24.9 ms to 2,495 ms at 100k.
\draw[zc/ref] ({\ax{1}},{\ay{24.945875}}) -- ({\ax{100}},{\ay{2494.5875}});
% Measured medians: 24.9, 246.2, 956.5 and 2,421.6 ms.
\draw[draw=black!88, line width=.8pt]
  ({\ax{1}},{\ay{24.945875}}) -- ({\ax{10}},{\ay{246.234}})
  -- ({\ax{40}},{\ay{956.453792}}) -- ({\ax{100}},{\ay{2421.61025}});
\foreach \r/\ms in {1/24.945875,10/246.234,40/956.453792,100/2421.61025}{
  \node[zc/solid] at ({\ax{\r}},{\ay{\ms}}) {};
}
\node[anchor=north west, zc/mask] at ({\ax{1}+.08},{\ay{24.945875}-.06}) {24.9};
\node[anchor=north west, inner sep=1.2pt] at ({\ax{10}+.1},{\ay{246.234}-.04}) {246.2};
\node[anchor=north west, zc/mask] at ({\ax{40}+.08},{\ay{956.453792}-.1}) {956.5};
\node[anchor=west, zc/mask] at ({\ax{100}+.12},{\ay{2421.61025}-.08}) {2,421.6};
\node[zc/note, anchor=south east, zc/mask] at ({\ax{100}-.06},{\ay{2494.5875}+.14}) {linear 2,495};
\node[zc/txt, zc/caps, zc/mask] at (1.25,3.72) {97.1x time for 100x rows};
\node[zc/note, zc/txt, zc/mask] at (1.25,3.32) {primary-key range seek per page};
% Panel (b): sink writes, log scale. Zero sits in its own column left of the axis break.
% Open squares on dashed bars are calculated counts (rows times 1, updates times 1), not runs.
% Gray triangles are the measured comparator. Solid circles are measured ZeroCDC.
\draw[zc/divider] (8.4,-.35) -- (8.4,5.15);
\def\lx#1{11.95+#1*.72}
\node[zc/txt, zc/head] at (8.65,5.0) {(b) Sink writes, log scale};
\node[zc/calc] at (8.75,4.55) {};
\node[zc/leg] at (8.9,4.55) {calculated count};
\node[zc/leg] at (11.25,4.55) {measured:};
\node[zc/cmp] at (12.75,4.565) {};
\node[zc/leg] at (12.95,4.55) {comparator};
\node[zc/solid] at (14.6,4.55) {};
\node[zc/leg] at (14.75,4.55) {ZeroCDC};
\foreach \j/\lab in {0/1,1/10,2/10\textsuperscript{2},3/10\textsuperscript{3},4/10\textsuperscript{4},5/10\textsuperscript{5}}{
  \draw[zc/guide] ({11.95+\j*.72},2.2) -- ({11.95+\j*.72},3.92);
  \draw[zc/guide] ({11.95+\j*.72},.55) -- ({11.95+\j*.72},1.74);
  \draw[zc/rule] ({11.95+\j*.72},.55) -- ({11.95+\j*.72},.48);
  \node[zc/note, anchor=north] at ({11.95+\j*.72},.43) {\lab};
}
\draw[zc/guide] (11.5,2.2) -- (11.5,3.92);
\draw[zc/guide] (11.5,.55) -- (11.5,1.74);
\draw[zc/rule] (11.35,.55) -- (11.65,.55);
\draw[zc/rule] (11.5,.55) -- (11.5,.48);
\node[zc/note, anchor=north] at (11.5,.43) {0};
\draw[zc/rule] (11.8,.55) -- (15.55,.55);
\draw[zc/rule] (11.66,.47) -- (11.74,.63);
\draw[zc/rule] (11.74,.47) -- (11.82,.63);
\node[zc/note] at (13.5,-.2) {sink writes, log scale, zero set apart};
% Group 1: 100k rows, 100 corrupted plus 20 orphan rows on Sink 1.
\node[zc/group] at (8.65,4.12) {100k rows, 0.12\% drift on Sink 1};
\foreach \y/\name/\w/\lab/\rem/\mark/\bar in {3.7/Blind full reload/5/{100,000}//calc/calcbar, 3.28/Refresh/2.0792/120/{833x fewer, all repaired}/solid/measbar}{
  \node[zc/txt] at (8.65,\y) {\name};
  \pgfmathsetmacro{\xw}{\lx{\w}}
  \draw[zc/\bar] (11.95,\y) -- (\xw,\y);
  \node[zc/\mark] at (\xw,\y) {};
  \node[anchor=west, fill=white, inner sep=1.2pt] (v) at (\xw+.12,\y) {\lab};
  \node[zc/note, anchor=west, fill=white, inner sep=1.2pt] at (v.east) {\rem};
}
\foreach \y/\name/\rem/\mark/\dy in {2.86/Snapshot diff/{120 left unrepaired}/cmp/.02, 2.44/Audit/{120 of 120 detected}/solid/0}{
  \node[zc/txt] at (8.65,\y) {\name};
  \node[zc/\mark] at (11.5,\y+\dy) {};
  \node[zc/note, anchor=west, fill=white, inner sep=1.2pt] at (11.75,\y) {\rem};
}
% Group 2: ClickHouse paused while 2,500 updates hit 50 keys.
\node[zc/group] at (8.65,1.98) {ClickHouse paused, 2,500 updates on 50 keys};
\foreach \y/\name/\w/\lab/\rem/\mark/\bar in {1.56/Raw update replay/3.3979/{2,500}//calc/calcbar, 1.14/Collapsed catch-up/2/100/{logical acks (25x)}/solid/measbar}{
  \node[zc/txt] at (8.65,\y) {\name};
  \pgfmathsetmacro{\xw}{\lx{\w}}
  \draw[zc/\bar] (11.95,\y) -- (\xw,\y);
  \node[zc/\mark] at (\xw,\y) {};
  \node[anchor=west, fill=white, inner sep=1.2pt] (v) at (\xw+.12,\y) {\lab};
  \node[zc/note, anchor=west, fill=white, inner sep=1.2pt] at (v.east) {\rem};
}
\end{tikzpicture}
\end{equation*}}

%% file: reconciliation/discussion.tex
\section{Formal verification}\label{sec:verified}

Subtle failures in state reconciliation require only a few
operations in an unexpected order, such as repairing one
sink just before the primary reverts a value, receiving an
acknowledgment after queuing a newer row or retrying a
deletion whose earlier request timed out in flight. To rule
out protocol-level bugs of this kind, we prove invariants
of the abstract protocol in Lean~4~\cite{lean4_2021} and
check bounded concurrent executions involving scans,
writes, crashes and recovery in TLA+~\cite{tlaplus2002}.
Both formalizations distinguish the authoritative primary
row, the fingerprint and queue entries saved in the hub and
the value an application query actually reads from each
sink, because an earlier request still in transit or
awaiting index refresh can continue affecting downstream
readers.

\textbf{Skipping unchanged rows.} A route past Bootstrap
skips a live row only when its remembered fingerprint
matches the copied columns, carries no dirty mark and
lies outside active and pending recovery ranges. Repairing
one sink marks its fingerprint dirty whenever the source
differs from the remembered digest (including confirmed
absence on a preserving route), ensuring that a later
source reversion or identical reinsertion is delivered
without causing other sinks to skip their updates.

\textbf{Retrying writes.} Keeping at most one waiting
write and one attempted write per key ensures that an
acknowledgment for an earlier attempt never clears a newer
waiting update, while replacing a waiting write preserves
any earlier repair cutoff. Marking timed-out or pre-restart
attempts uncertain forces readback verification on retry
and prevents a later pre-send failure from refunding a
deletion allowance.

\textbf{Removing rows.} Incomplete or failed source
responses never establish absence. Per-pass deletion
limits use the pre-pass remembered key count so sink-only
orphans absent from the baseline do not inflate the
denominator, halting the route before any batch would
cross the cap. On non-atomic sources, deletions also
require two negative lookups across distinct passes, while
any live observation resets suspicion.

\textbf{Convergence.} Conditional Lean~4 theorems prove
per-key convergence once a source row's copied columns
stop changing under the service, coverage, storage and
repair conditions of Section~\ref{sec:choose}, while
symmetry-free temporal TLC checks verify multi-sink
convergence over bounded two-route runs once the source
settles with at least one live key. Separate active and
pending recovery sets also preserve ranges added mid-pass.

A companion paper establishes a lower bound on repairing
silent drift~\cite{loglesstheory2026}. With one unknown
drifted row among \(N\) candidates and \(q < N\)
individual sink reads, any sound repair can require
\(N - q\) destination writes in the worst case, so a
pipeline that never reads the sink (\(q = 0\)) may have to
rewrite all \(N\) rows even if primary reads are free.
Compare-before-write \emph{Refresh}
pays that paged inspection cost so destination writes scale
with actual discrepancies rather than table size, matching
the 120 logical writes in Section~\ref{sec:v2drift}.

\textbf{Verification artifacts and boundaries.} Lean~4
checks 225 theorems across seven protocol modules with
zero \id{sorry} placeholders, fresh kernel replay and only
the standard axioms (\id{propext}, \id{Classical.choice}
and \id{Quot.sound}). In TLA+, 28 modules define 237
registered TLC~\cite{tlc1999} configurations following
model-before-code and trace-guided testing
practices~\cite{aws_fm2015,mocket2023}. Within their
configured bounds, 26 clean safety checks and 12
symmetry-free temporal checks explore exhaustively.
Alongside three trace exports, 167 safety and 29 temporal
negative-control mutations confirm that removing individual
protocol guards produces counterexamples. In the
Rust workspace, 129 unit tests (including 54 adversarial
regressions), two model-trace replay fixtures, 11
integration tests and eight live Docker fault suites
exercise the implementation. Building two independent
prototypes strictly from the specification also uncovered
an ordering detail on preserving-route absence: comparing
against the remembered fingerprint before recording a
repair exclusion ensures that a later identical reinsertion
stays marked dirty.

These formal results verify the abstract protocol under
explicit environment assumptions: the source must return
authoritative results in consistent primary-key order,
local SQLite commits must survive restarts, distinct values
encountered by the hub must not collide under SHA-256 and
sinks must eventually make successful writes visible.
Unlike end-to-end verified systems such as IronFleet, Verdi
and Igloo~\cite{ironfleet2015,verdi2015,igloo2020}, our
Rust implementation, SQLite store and database adapters
have no machine-checked refinement proof connecting
executable code to the abstract models.

\section{Related work}\label{sec:discuss}

DBLog copies existing rows in primary-key chunks while a
connector continues reading the transaction
log~\cite{dblog2020}, Generalized DBLog formalizes the
conditions under which chunk reads combine safely with the
change stream~\cite{gendblog2026} and a subsequent
extension uses keys absent from bracketed chunks to remove
orphan rows downstream~\cite{orphans2026}. All three
designs rely on source-log access that read-only database
roles withhold, while stream-only connectors do not read
sinks back during chunk passes unless paired with an
external drift process. Operating without source-log access also changes
delete-reinsert ordering. A log places a deletion ahead of
a later reinsertion of the same key. Read-only queries
prove absence only at the instant checked, so a concurrent
reinsertion can race an in-flight deletion until a later
visit reconciles the row.

Applications that must act on every state transition or
maintain general relational views over delta streams
require an ordered event history from a commit
log~\cite{olep2019}, database triggers or a transactional
outbox~\cite{dualwrite2026} feeding incremental view
maintenance engines such as
DBSP~\cite{dbsp2023}. Even with a commit log, recovering
unfinished side-effecting deliveries without duplicating or
dropping effects requires sink-side acceptance evidence and
fencing~\cite{dualwrite2026}. ZeroCDC targets current-state
copies rather than transition-triggered side effects or
cross-table incremental joins, letting the hub coalesce
intermediate updates and retry the latest primary row
idempotently through one queue per sink.

Early data-warehousing work distinguished sources exposing
logs, queryable tables or periodic snapshots~\cite{widom1995}.
Snapshot differencing finds net source changes by comparing
successive copies~\cite{labio1996}, whereas differential
refresh schemes~\cite{lindsay1986} and transactionally
maintained change indexes such as CloudKit~\cite{shraer2018}
rely on source-side auxiliary tables or storage-engine
cursors with bounded tombstone retention. Polling a
modification timestamp avoids source logs when every writer
maintains the column, yet it misses hard deletions and
pre-commit timestamps that commit out of
order~\cite{jensen2001}. ZeroCDC keeps per-sink digests
locally without modifying the source schema and extends
comparison to what each sink currently returns.

When both endpoints can compute matching summaries over key
ranges, Merkle trees and hierarchical range
checksums~\cite{coelho2006,merkle1987,dynamo2007},
polynomial set sketches~\cite{minsky2003} and invertible
Bloom lookup tables~\cite{iblt2011,eppstein2011} locate
small differences with less network transfer than streaming
rows. Those schemes require compatible representations and
endpoint-side summary computation across stores, whereas
ZeroCDC streams
full rows to the local hub during scans and audits so
read-only sources can replicate to heterogeneous engines.

Retaining deletion records while delayed updates remain
possible echoes epidemic anti-entropy~\cite{demers1987}.
Time-bounded leases exclude stale writers under bounded
clock drift when writers
cooperate~\cite{leases1989,memcache2013}, lock sequencers
let storage servers reject superseded
clients~\cite{chubby2006} and state-reconciling controllers
must account for requests still in flight~\cite{anvil2024}.
Because the hub cannot fence an in-transit request against
a sink that ignores client fencing tokens, it keeps one
batch in flight per sink. It verifies readback on uncertain
retries and repairs and relies on subsequent passes if a
delayed packet lands.

\section{Conclusion}\label{sec:conclusion}

When a primary database exposes its transaction log and
grants replication access, log-based CDC remains the more
direct way to propagate changes without rescanning tables,
just as consumers that act on every intermediate transition
need an event log or transactional outbox. Derived
stores such as search indexes, caches and analytical tables
that only require current row state still need an online
initial copy, ongoing updates and a safe way to recover
when downstream data drifts under read-only source access.
ZeroCDC coordinates those tasks through one local hub with
no source-log access or schema changes. It shares
primary-key scans across sinks and inspects live
destinations during audits and repairs, fixing missing
rows, wrong values and dedicated-sink orphans that
source-only checks miss.

Giving up source logs and helper objects shifts recurring
read work onto the primary and ties full-pass duration and
local fingerprint storage to table size. In our local
100,000-row container tests, a PostgreSQL primary
sustained 1,000 offered transactions per second in every
mode, absorbing the extra reads in higher CPU use and
commit latency. Eight unthrottled writers saw peak
throughput fall by 23.5\% under background scanning and
35.8\% with per-commit hints. Although a single full-table
snapshot query finished an unchanged pass faster than paged
scanning, per-sink digests used 4.49 times less compacted
local storage and let three-way \emph{Refresh} repair 120
silent discrepancies in one sink without rewriting the
other.

For a small table refreshed infrequently, a scheduled
snapshot dump or reload can be simpler to run than a
persistent hub. ZeroCDC suits ordered-key tables whose scan
interval and local digests fit within primary read budgets
and disk capacity when several sinks need to stay fresh and
recoverable in place without dual-write races. Future work
includes composite primary keys, multi-host hub
availability, production rollout studies and sink-enforced
fencing against delayed writes.